\documentclass[11pt,a4paper]{article}
\usepackage[T1]{fontenc}
\usepackage[utf8]{inputenc}
\usepackage{lmodern}
\usepackage[margin=27mm]{geometry}
\usepackage{amsmath,amssymb,mathtools,mathrsfs}
\usepackage{microtype}
\usepackage[numbers,sort&compress]{natbib}
\usepackage{xurl}
\usepackage{xcolor}
\usepackage[labelsep=period]{caption}
\usepackage{tikz}
\usetikzlibrary{arrows.meta,decorations.markings}
\usepackage{soul}
\usepackage[colorlinks=true,linkcolor=black,citecolor=black,urlcolor=black]{hyperref}
\hypersetup{pdftitle={Killing for Symmetry: Constructing Functional Measures in Quantum Field Theory},pdfauthor={Iberê Kuntz and Amanda Malagi},pdfsubject={Symmetry constraints on geometric functional measures}}
\numberwithin{equation}{section}
\allowdisplaybreaks[1]
\newcommand{\doi}[1]{doi: \href{https://doi.org/#1}{\nolinkurl{#1}}}

\title{Killing for Symmetry: Constructing Functional Measures in Quantum Field Theory}
\newcommand{\authoremail}{\href{mailto:kuntz@fisica.ufpr.br}{\nolinkurl{kuntz@fisica.ufpr.br}}, \href{mailto:amandamalagi@ufpr.br}{\nolinkurl{amandamalagi@ufpr.br}}}
\author{Iber\^e Kuntz$^a$, Amanda Malagi$^a$\\[0.7em]
\small\textit{$^a$Departamento de F\'isica, Universidade Federal do Paran\'a,}\\
\small\textit{PO Box 19044, Curitiba -- PR, 81531-980, Brazil}\\[0.5em]
\small\textit{E-mail:} \authoremail}

\date{}
\begin{document}
\maketitle
\begin{abstract}
The functional measure of a quantum field theory is often justified through canonical quantization,
yet carrying out that construction can be difficult for general interactions. We develop a
complementary approach in which symmetry guides the construction of the measure. Requiring the
known symmetry generators to be Killing fields gives equations for a metric on configuration space,
whose volume defines an invariant measure. At finite regularization, we show that every smooth
positive invariant density for a compact symmetry group can be realized by an invariant metric.
Applications to the $O(3)$ nonlinear sigma model and a complex scalar with global $U(1)$ symmetry
illustrate contrasting outcomes. Within the class of ultralocal measures considered, the former recovers the
standard spherical measure up to normalization, whereas the latter admits families of invariant
measures. Flat and curved metrics can also define the same measure, so geometric freedom need not
represent additional quantum freedom. We examine how the remaining measure dependence enters the
quantum theory and explain why Ward identities alone cannot fix it. Reflection positivity provides a consistency condition on the complete Euclidean weight, while matching to an independent canonical quantization prescription can further constrain the remaining measure freedom. The
resulting framework organizes candidate measures in the spirit of effective field theory while
identifying the information that symmetry leaves undetermined.
\end{abstract}

\section{Introduction}
\label{sec:1}

The path-integral formulation of quantum field theory requires the specification of both a classical
action and a functional integration measure. Although considerable attention is generally devoted to
the construction of the action, the measure is often treated as a formal object, with its definition
left implicit or justified through canonical quantization. Nevertheless, the functional measure
plays an essential role in the quantum theory. Its transformation properties are especially relevant
to the fate of classical symmetries after quantization, as illustrated by quantum anomalies in the
path-integral formulation \cite{Fujikawa1979,Fujikawa1983,Filoche2023,Parhizkar2024}. More generally, different prescriptions for the
measure may correspond to different quantum theories, even when the underlying classical action is
unchanged.

In the canonical approach, the configuration-space functional measure can be obtained by integrating
out the momenta from the phase-space path integral. When the Hamiltonian is quadratic in the
canonical momenta, the integration is Gaussian and yields a measure involving the determinant of the
kinetic matrix. This gives the familiar identification of the metric with the coefficient of
the quadratic kinetic term. However, this derivation relies on the particular structure of the
momentum dependence. More general theories, including those with higher-order derivative
interactions, need not admit such a simple Gaussian integration, while constrained and gauge systems
require additional considerations \cite{Buchbinder1987}. Consequently, the identification of the configuration-space
metric with the kinetic matrix cannot be regarded as a universal prescription for constructing
functional measures.

These limitations are especially relevant in effective field theories, where the action contains
increasingly general interactions organized according to their suppression by some characteristic
energy scale. Higher-derivative operators can modify the relation between canonical momenta and
velocities, and the corresponding momentum integration may become substantially more complicated \cite{Andrzejewski2011,Hamamoto2000}.
This motivates an approach that constrains the measure without requiring the canonical momentum
integration to be performed explicitly.

Such an alternative is provided by the geometric formulation of quantum field theory, in
which field configurations are regarded as points of an infinite-dimensional manifold equipped with
a metric. In this setting, the functional measure can be formally constructed in analogy with the
invariant volume element of Riemannian geometry. Denoting the configuration-space coordinates
collectively by $\varphi^i$, and the corresponding metric by $G_{ij}[\varphi]$, one writes
\begin{equation}
\label{eq:1-1}
d\mu_G[\varphi]
=\mathcal D\varphi\,\sqrt{|\operatorname{Det}G_{ij}[\varphi]|}.
\end{equation}
This expression is formal until an appropriate regularization is specified, but it provides a
geometrical framework for discussing the measure and its transformation properties. In particular,
the metric determines a volume element that transforms covariantly under changes of field
coordinates. Its specification therefore provides a possible definition of the functional measure
independently of whether the metric can be obtained through Gaussian integration over canonical
momenta. We restrict attention to positive-definite bosonic metrics and use continuum
notation, with functional determinants regularized when needed.

The geometric construction of functional measures has a substantial history.
Invariant measures were constructed from field-space inner products, and their
relation to canonical quantization was examined in Ref.~\cite{Toms1987}. The geometry of field
space and gauge orbits was used to study gauge-theory measures in
Refs.~\cite{Ellicott1989,Ellicott1991}. Related constructions were developed for integration over
geometries \cite{Mottola1995}. More recent discussions have examined how the choice of measure enters
quantum equivalence, field redefinitions, and diffeomorphism invariance
\cite{FallsHerreroValea2019,Bonanno2025}.

When the canonical momentum integration cannot be carried out explicitly, one can still ask which
measures are compatible with the known symmetries of a theory. Effective field theory suggests how to
organize this question. One first constructs the interactions compatible with the relevant symmetries
and other physical principles, leaving coefficients to be constrained by matching or experiment
\cite{Weinberg1979}. We apply the same logic to the functional measure, without requiring the microscopic theory to be specified. The prescribed field
transformations constrain the admissible metrics and their volume densities, while the remaining
functions or parameters record information that symmetry alone cannot supply. Whenever an
independent canonical construction is available, its configuration-space weight provides matching
information for these candidates. The comparison concerns the complete quantum prescription,
including both the action and the measure.

Earlier work by the present authors and their collaborators examined functional-measure
contributions to electroweak effective actions and cosmological phase transitions
\cite{Kuntz2024,Berganholi2025}, as well as gravitational and hydrodynamic applications
\cite{Casadio2025,KuntzRocha2025}. An EFT expansion of the metric defining the gravitational measure was developed
in Ref.~\cite{KnopkiKuntz2025}. The present work systematizes and extends the symmetry-based construction used in these
applications, examining how symmetry constrains the measure and what additional information is needed
to select it.

We therefore investigate the construction of functional measures by taking the prescribed symmetry
transformations as the starting point. An infinitesimal transformation of the fields defines a
vector field $V_A$ on configuration space. Requiring this transformation to generate an isometry of
the configuration-space metric leads to the Killing equations,
\begin{equation}
\label{eq:1-2}
\mathcal L_{V_A}G_{ij}=0.
\end{equation}
A positive-definite metric satisfying these equations induces a volume element invariant under the
corresponding transformations, provided they preserve the integration domain. Thus, rather than
testing whether a previously selected metric preserves a symmetry, we use the symmetry generators
to determine the compatible geometries.

Symmetry preservation does not generally determine a unique measure. It restricts the admissible
possibilities, whose remaining freedom may depend on independent functions or parameters.
Additional information, including the global structure of configuration space, locality, quantum
consistency, and matching to an independently defined theory, may be necessary to constrain that
freedom. In this sense, the Killing construction provides a first stage in determining the
functional measure. Further input is needed to select a quantum theory from the possibilities it
allows.

In this paper, we develop this construction systematically and investigate the freedom left by the
Killing equations. Our aim is to establish how much can be learned about the functional measure from
symmetry alone, before independent canonical quantization data or further physical requirements are supplied.
We distinguish the freedom in the metric from the freedom in its volume density and show why they
need not coincide. At finite regularization, we prove that every smooth positive invariant density
for a smoothly acting compact symmetry group can be realized by an invariant positive-definite
metric, when no further restrictions are imposed on that metric.

We illustrate the construction through two complementary scalar examples. For the nonlinear $O(3)$
sigma model, we recover the familiar spherical measure within the class of ultralocal target-space
metrics. Its density is field dependent in stereographic coordinates. For a complex scalar with
global $U(1)$ symmetry, by contrast, we obtain families of invariant metrics and measures. We also
exhibit flat and curved metrics with the same volume density, making explicit why different
geometries need not yield different integration measures. These examples demonstrate both the
usefulness of the method and the limitations of symmetry as a selection principle.

We then examine how the resulting measures enter the quantum theory through Ward identities,
field redefinitions, the effective action, and renormalization. This analysis separates the freedom
permitted by symmetry from the additional requirements of a consistent quantum theory. In
particular, we explain how changes in the measure can be represented by changes in the action, so
physical matching must constrain their combined contribution to the functional integral. The
construction therefore provides a framework for organizing candidate measures even when the
canonical calculation is unavailable, while leaving their physical selection to further consistency
conditions and independent quantum information.

This paper is organized as follows. Section~\ref{sec:2} reviews the canonical origin of the measure
and establishes the geometric condition for symmetry preservation. Section~\ref{sec:3} develops the
inverse Killing construction in adapted coordinates and relates its solutions to invariant densities
for compact groups. Section~\ref{sec:4} applies the method to the nonlinear $O(3)$ sigma model and a
complex scalar with global $U(1)$ symmetry, illustrating how differently symmetry constrains their
measures. Section~\ref{sec:5} follows these measures into the quantum theory through Ward
identities, field redefinitions, and the one-loop effective action. It then discusses
renormalization, physical consistency, and matching to an independent canonical prescription.
Section~\ref{sec:6} presents our conclusions.

\section{Functional measures and symmetry}
\label{sec:2}

The construction of a quantum field theory requires a prescription for integrating over its field
configurations. In the conventional canonical formulation, this prescription can be obtained from
the phase-space path integral, while in the geometric approach it is associated with a volume element
on configuration space. These constructions are closely related, but Gaussian momentum integration
does not provide a general rule for identifying the metric defining the measure. In this section, we examine
their connection and establish the conditions under which a geometric functional measure preserves
a prescribed symmetry.

\subsection{The functional measure from canonical quantization}
\label{sec:2-1}

Consider a theory described by generalized coordinates $q^I(t)$ and their conjugate momenta
$p_I(t)$. Its phase-space path integral takes the form
\begin{equation}
\label{eq:2-1}
Z=\int\mathcal Dq\,\mathcal Dp\,
\exp\left[
\frac{i}{\hbar}
\int dt\,\left(p_I\dot q^I-H(q,p)\right)
\right],
\end{equation}
where $H(q,p)$ denotes the Hamiltonian. We first consider unconstrained bosonic variables with a
fixed time-slicing prescription. Constrained systems require the corresponding constraint factors
and, when gauge freedom is present, gauge fixing. The configuration-space formulation is obtained by
performing the momentum integrations.

For a Lagrangian quadratic in the velocities,
\begin{equation}
\label{eq:2-2}
L(q,\dot q)
=
\frac12K_{IJ}(q)\dot q^I\dot q^J
+A_I(q)\dot q^I
-V(q),
\end{equation}
the conjugate momenta are
\begin{equation}
\label{eq:2-3}
p_I=K_{IJ}(q)\dot q^J+A_I(q).
\end{equation}
Assuming that $K_{IJ}$ is positive definite, the Hamiltonian becomes
\begin{equation}
\label{eq:2-4}
H(q,p)
=
\frac12K^{IJ}(q)
\left[p_I-A_I(q)\right]
\left[p_J-A_J(q)\right]
+V(q),
\end{equation}
where $K^{IJ}$ is the inverse of $K_{IJ}$.

The momentum dependence is Gaussian, and the integrations over $p_I$ can be performed explicitly.
Completing the square amounts to shifting the integration variable to
$\widetilde p_I=p_I-A_I-K_{IJ}\dot q^J$. The phase-space exponent then contains
\begin{equation}
p_I\dot q^I-H(q,p)
=L(q,\dot q)-\frac12K^{IJ}\widetilde p_I\widetilde p_J.
\end{equation}
The Gaussian quadratic form is $K^{-1}$, so the integration produces a factor proportional to
$(\det K)^{1/2}$. Applying this result along the path gives the conventional measure factor
\cite{Bastianelli1998}. With the time-slicing and ordering prescription understood, the
configuration-space path integral takes the schematic form
\begin{equation}
\label{eq:2-5}
Z=
\int\mathcal Dq\,
\sqrt{|\operatorname{Det}K_{IJ}[q]|}\,
\exp\left(\frac{i}{\hbar}S[q]\right).
\end{equation}
The functional determinant is understood here as the product of the finite-dimensional determinants
obtained at successive time slices, with field-independent normalization factors suppressed.
Depending on the quantization prescription, additional ordering- and regularization-dependent
contributions to the action may also be necessary. These subtleties are familiar in path integrals
on curved configuration spaces \cite{Bastianelli1998}.

Equation~\eqref{eq:2-5} provides the conventional motivation for identifying the metric defining the
functional measure with the coefficient of the quadratic kinetic term. However, this identification
is a consequence of the Gaussian momentum integration, rather than a general requirement on the
geometry of configuration space.

For theories with more general momentum dependence, the integration need not be Gaussian. For
example, a Hamiltonian containing terms quartic in the momenta leads to a functional integral of the
form
\begin{equation}
\label{eq:canonicalstep}
\int\mathcal Dp\,
\exp\left[\frac{i}{\hbar}\int dt\,\bigl(p\dot q-H(q,p)\bigr)\right],
\end{equation}
with the path $q(t)$ held fixed during the momentum integration. In general this result cannot be
reduced to a field-dependent kinetic determinant multiplying the exponential of the classical
configuration-space action. Its dependence on the fields, their time derivatives, and the
regularization prescription can be more complicated. Higher-derivative effective theories,
constrained systems, and theories with nontrivial phase-space structures can introduce related
difficulties.

These observations do not invalidate the canonical construction, which remains a fundamental way of
defining a quantum theory. Rather, they show that its familiar Gaussian result does not provide a
universal prescription for identifying a configuration-space metric. When the canonical integration
is unavailable or difficult to implement, it is therefore useful to investigate which geometric
measures are compatible with the known properties of the theory, without assuming in advance that
their metric must coincide with the kinetic matrix.

\subsection{Configuration-space geometry and the functional measure}
\label{sec:2-2}

Let $\mathcal F$ denote the configuration space of a field theory. Its points correspond to complete
field configurations $\varphi^I(x)$, where $I$ labels the field components and $x$ denotes the
spacetime coordinates. Following DeWitt's condensed notation, we write
\begin{equation}
\label{eq:2-6}
\varphi^i\equiv\varphi^I(x),
\end{equation}
so that the index $i$ collectively represents the field label and the spacetime argument. Repeated
condensed indices imply summation over discrete labels and integration over continuous coordinates.
We use $\det$ for pointwise or finite matrices and $\operatorname{Det}$ and $\operatorname{Tr}$ for
functional operators. At a finite regulator, the latter are represented by matrix determinants
and traces over the retained component and spacetime indices.

A metric on configuration space defines a line element
\begin{equation}
\label{eq:2-7}
ds_{\mathcal F}^2
=
G_{ij}[\varphi] \,d\varphi^i d\varphi^j,
\end{equation}
where $G_{ij}$ is a symmetric tensor that may depend on the field configuration. We assume that the
bosonic metric is positive definite. Other signatures can be considered using an appropriate
volume density, but they will not be needed here. We do not restrict the metric to be ultralocal.\footnote{An ultralocal metric couples field variations only at the same
spacetime point. Its kernel is proportional to a spacetime delta function, with no derivatives
acting on that function.} Its components may therefore relate variations of the fields at different spacetime
points.

In analogy with ordinary Riemannian geometry, the metric determines the functional
volume element in Eq.~\eqref{eq:1-1}. We denote its density in the chosen field coordinates by
$\rho_G$ and write
\begin{equation}
d\mu_G[\varphi]=\rho_G[\varphi]\,\mathcal D\varphi,
\end{equation}
where
\begin{equation}
\label{eq:functional-density}
\rho_G[\varphi]=\sqrt{\operatorname{Det}G_{ij}[\varphi]}.
\end{equation}
The density supplies the metric-dependent weight multiplying the coordinate integration element
$\mathcal D\varphi$. For the identities below, the metric determinant and the integration variables are defined using
the same finite-dimensional regularization, such as a finite-volume lattice for the scalar examples.
We use continuum notation for convenience, but the existence of a renormalized continuum limit must
be established separately. The regularization of the one-loop determinant will be discussed explicitly
in Sec.~\ref{sec:5-4}.

The Euclidean generating functional can then be written as
\begin{equation}
\label{eq:2-10}
Z[J]
=
\int_{\mathcal F}d\mu_G[\varphi]\,
\exp\left[
\frac{1}{\hbar}\left(-S[\varphi]+J_i\varphi^i\right)
\right].
\end{equation}
Under an invertible field redefinition $\varphi^i=\varphi^i(\Phi)$, with primed condensed indices
labeling the new coordinates, the metric transforms as a rank-two covariant tensor,
\begin{equation}
\label{eq:2-11}
G'_{i'j'}[\Phi]
=
\frac{\delta\varphi^i}{\delta\Phi^{i'}}
\frac{\delta\varphi^j}{\delta\Phi^{j'}}
G_{ij}[\varphi(\Phi)].
\end{equation}
Consequently,
\begin{equation}
\label{eq:2-12}
\sqrt{\operatorname{Det}G'[\Phi]}
=
\left|\operatorname{Det}\frac{\delta\varphi}{\delta\Phi}\right|
\sqrt{\operatorname{Det}G[\varphi(\Phi)]},
\end{equation}
and the Jacobian of the coordinate transformation is compensated by the transformation of the
metric determinant. The volume element is therefore independent of the coordinates used to describe
the same configuration space. The absolute value gives the positive Jacobian required for an
integration measure. It can be omitted when the Jacobian determinant is positive, as it is for
smooth invertible transformations connected to the identity.

This coordinate independence is a statement of covariance. Under a field redefinition, the metric,
action, integration domain, and field insertions are all reexpressed in the new variables, leaving the
functional integral unchanged. Symmetry transformations instead act on the fields with the theory's defining
structures held fixed. For measure invariance, the prescribed transformation must
preserve the volume element itself. Isometries satisfy this requirement because they preserve the
metric, but volume-preserving transformations need not be isometries. A symmetry of the full quantum
theory must also preserve the action and integration domain. These requirements are examined next.

\subsection{Symmetries and invariance of the measure}
\label{sec:2-3}

Consider an infinitesimal transformation of the fields,
\begin{equation}
\label{eq:2-13}
\delta\varphi^i
=
\epsilon V^i[\varphi],
\end{equation}
where $\epsilon$ is an infinitesimal parameter and $V^i[\varphi]$ specifies the transformation.
Geometrically, these components define a vector field
\begin{equation}
V=V^i[\varphi]\frac{\delta}{\delta\varphi^i}
\end{equation}
on configuration space. The Lie derivative gives the infinitesimal change of the measure along
this transformation. Using the density defined in Sec.~\ref{sec:2-2} together with Cartan's magic formula~\cite{Lee2013}
\begin{equation}
    \mathcal L_V d\mu_G=(\nabla_i V^i) d\mu_G,
\end{equation}
we obtain
\begin{equation}
\mathcal L_Vd\mu_G
=\left(V^i\frac{\delta\rho_G}{\delta\varphi^i}
+\rho_G\frac{\delta V^i}{\delta\varphi^i}\right)\mathcal D\varphi
=\frac{\delta}{\delta\varphi^i}\left(\rho_G V^i\right)\mathcal D\varphi.
\end{equation}
The first term comes from the field dependence of $\rho_G$, and the second from the Jacobian
of the coordinate integration element. Their sum must vanish for the measure to be invariant,
which gives
\begin{equation}
\label{eq:2-14}
\frac{\delta}{\delta\varphi^i}\left(\rho_G V^i\right)=0,
\end{equation}
or, after dividing by the positive density $\rho_G$,
\begin{equation}
\label{eq:2-15}
\frac{\delta V^i}{\delta\varphi^i}
+
V^i\frac{\delta\ln\rho_G}{\delta\varphi^i}
=0.
\end{equation}
This form makes the cancellation particularly clear. The first term is the divergence of the
generator in the chosen coordinates; the second is the change of the logarithmic density along
its trajectories. Thus a nonzero coordinate divergence can be compensated by a field-dependent
density, leaving the full measure invariant.

To construct densities that satisfy this condition, we can use their relation to the metric.
Under the same transformation the change of the metric is given by its Lie derivative,
\begin{equation}
\label{eq:2-16}
(\mathcal L_VG)_{ij}
=
V^k\frac{\delta G_{ij}}{\delta\varphi^k}
+
\left(\frac{\delta V^k}{\delta\varphi^i}\right)G_{kj}
+
\left(\frac{\delta V^k}{\delta\varphi^j}\right)G_{ik}.
\end{equation}
Contracting with the inverse metric and using
$\delta\ln\sqrt{\operatorname{Det}G}=\tfrac12\operatorname{Tr}(G^{-1}\delta G)$ gives
\begin{equation}
\label{eq:2-17}
\frac12(G^{-1})^{ij}
(\mathcal L_VG)_{ji}
=
\frac{\delta V^i}{\delta\varphi^i}
+
V^k\frac{\delta\ln\rho_G}{\delta\varphi^k}.
\end{equation}
The right-hand side is precisely the combination that controls measure invariance in
Eq.~\eqref{eq:2-15}. We therefore obtain
\begin{equation}
\label{eq:2-18}
\mathcal L_Vd\mu_G
=
\frac12
\operatorname{Tr}
\left(G^{-1}\mathcal L_VG\right)
d\mu_G.
\end{equation}
Only the trace of the metric variation enters the measure. In particular, if the whole metric
is invariant,
\begin{equation}
\label{eq:2-19}
\mathcal L_VG=0,
\end{equation}
then its volume element is invariant as well,
\begin{equation}
\label{eq:2-20}
\mathcal L_Vd\mu_G=0.
\end{equation}
Equation~\eqref{eq:2-19} is the Killing equation, and a vector field satisfying it
generates a local isometry of configuration space. It is a sufficient condition for measure
invariance, but not a necessary one. Indeed, Eq.~\eqref{eq:2-18} only requires
\begin{equation}
\label{eq:2-21}
\operatorname{Tr}
\left(G^{-1}\mathcal L_VG\right)=0,
\end{equation}
even if the individual components of $\mathcal L_VG$ do not vanish. Volume preservation is
therefore a weaker condition than metric invariance.

In the present work, we adopt the stronger Killing condition as a constructive principle. It gives
equations for the complete metric tensor rather than only its determinant. The solutions need not be
unique, and their relation to the full set of invariant densities depends on the symmetry group.

\section{Constructing symmetry-preserving functional measures}
\label{sec:3}

The Killing condition established in Sec.~\ref{sec:2} can now be used to construct the measure.
In the usual Killing problem, one starts from a metric and looks for transformations that preserve
it. Here we reverse the question. The symmetry transformations are known from the field theory,
and we seek metrics for which those transformations are isometries. Their volume elements then
provide invariant functional measures. We refer to this construction as the inverse Killing
problem.

The practical task is therefore to solve for the metric while keeping the transformation laws
fixed. We first explain how a suitable choice of field coordinates simplifies these equations and
makes their remaining freedom explicit. We then examine whether the resulting metrics can describe
all invariant densities, before organizing that freedom in a form suitable for effective field
theory.

\subsection{Symmetries as constraints on the configuration-space metric}
\label{sec:3-1}

Consider a theory with symmetry group $\mathcal G$, and denote the vector fields generating its
continuous transformations by $V_A$. For each generator $V_A$, the infinitesimal field variation has
the form introduced in Eq.~\eqref{eq:2-13}. Allowing independent parameters $\epsilon^A$, we can
write their combined action as
\begin{equation}
\label{eq:3-1}
\delta\varphi^i
=
\epsilon^A V_A^i[\varphi].
\end{equation}
The unknown quantities are the components of the metric whose volume element will define the
measure. Requiring each transformation to be an isometry gives
\begin{equation}
\label{eq:3-2}
V_A^k\frac{\delta G_{ij}}{\delta\varphi^k}
+
\frac{\delta V_A^k}{\delta\varphi^i}G_{kj}
+
\frac{\delta V_A^k}{\delta\varphi^j}G_{ik}
=0.
\end{equation}
These equations must hold simultaneously for the same $G_{ij}$. Thus, solving the equation for one
generator is only a first step when the theory has several independent symmetries. The other
generators impose further restrictions on the functions left by that solution.

Because the generators are fixed, Eq.~\eqref{eq:3-2} is linear in the metric and its first
derivatives. Its solutions may contain arbitrary functions, and not every solution need be a
positive-definite metric. We must therefore impose positivity and regularity on the chosen field
domain after solving the symmetry equations. The determinant of each admissible solution then
gives a candidate measure.

We stress that this procedure imposes more than the volume-preservation condition
\eqref{eq:2-14}. It determines an invariant metric, from which the density follows, rather than
solving directly for the density alone. Whether this stronger condition misses any invariant
measures is a separate question, addressed in Sec.~\ref{sec:3-3}. To see first how the metric
equations can be solved, it is useful to choose coordinates adapted to the symmetry.

\subsection{Construction in symmetry-adapted coordinates}
\label{sec:3-2}

The idea of adapted coordinates is familiar from rotations in a plane. The angle changes under the
rotation, while the radius remains fixed. A rotationally invariant metric is consequently
independent of the angle. The same idea applies locally to a general continuous transformation.
We explain it for a single nonzero generator $V$, using a finite set of field coordinates. In the
scalar applications below, these are coordinates on target space, the space of field values at one
spacetime point. For the full configuration space, the argument can be applied with a
finite-dimensional regulator.

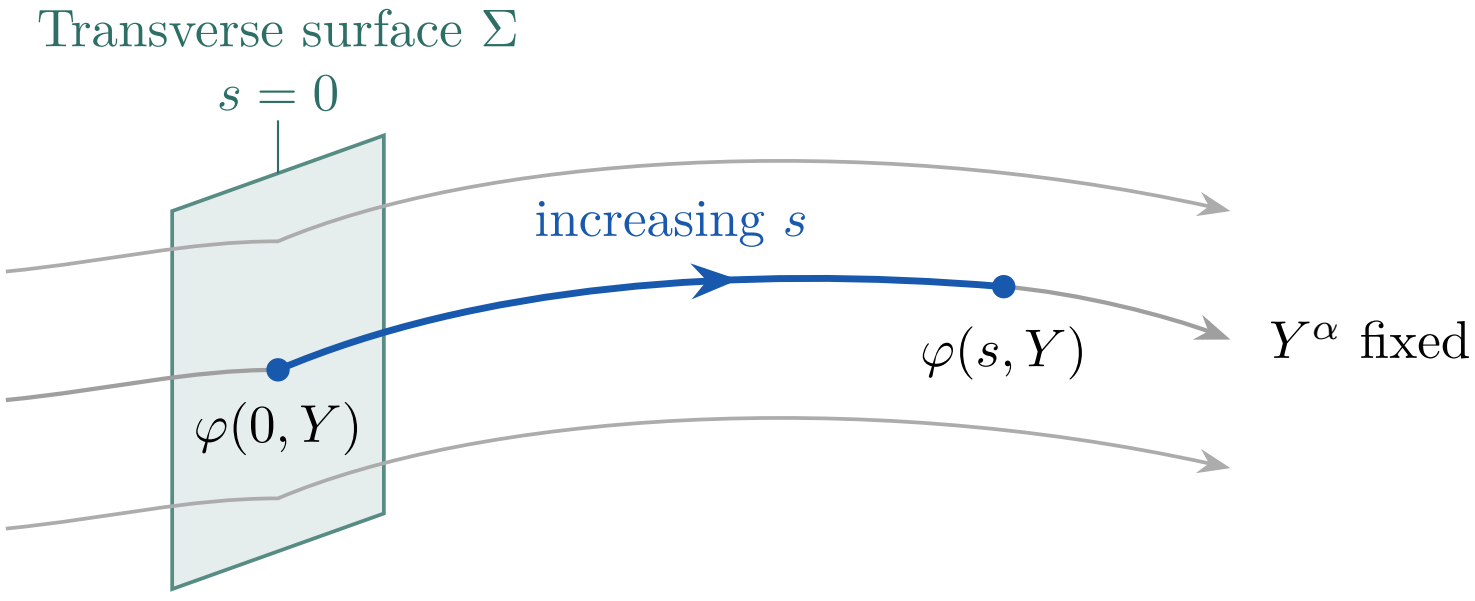
\begin{figure}[tbp]
\centering
\begin{tikzpicture}[x=1cm,y=1cm,>=Stealth,font=\small]
\definecolor{flowblue}{RGB}{24,89,174}
\definecolor{sectionteal}{RGB}{45,111,102}
\filldraw[fill=sectionteal!12,draw=sectionteal!80,line width=0.7pt]
 (1.0,-1.45) -- (2.4,-0.95) -- (2.4,1.55) -- (1.0,1.05) -- cycle;
\node[sectionteal,align=center] at (1.7,2.05) {Transverse surface $\Sigma$\\$s=0$};
\draw[sectionteal,thin] (1.7,1.65) -- (1.7,1.30);
\draw[gray!65,line width=0.7pt,->] (-0.1,0.65) .. controls (0.6,0.72) and (1.1,0.85) .. (1.7,0.85)
 .. controls (3.0,1.40) and (5.5,1.60) .. (8.0,1.05);
\draw[gray!65,line width=0.7pt,->] (-0.1,-1.05) .. controls (0.6,-0.98) and (1.1,-0.85) .. (1.7,-0.85)
 .. controls (3.0,-0.30) and (5.5,-0.10) .. (8.0,-0.65);
\draw[gray!75,line width=0.8pt] (-0.1,-0.20) .. controls (0.6,-0.13) and (1.1,0) .. (1.7,0);
\draw[flowblue,line width=1.3pt,postaction={decorate},
 decoration={markings,mark=at position 0.64 with {\arrow{Stealth}}}]
 (1.7,0) .. controls (3.0,0.55) and (4.7,0.70) .. (6.5,0.55);
\draw[gray!75,line width=0.8pt,->] (6.5,0.55) .. controls (7.0,0.51) and (7.6,0.35) .. (8.0,0.20);
\fill[flowblue] (1.7,0) circle (2.2pt);
\fill[flowblue] (6.5,0.55) circle (2.2pt);
\node[anchor=north,inner sep=3pt] at (1.7,-0.10) {$\varphi(0,Y)$};
\node[anchor=north,inner sep=3pt] at (6.5,0.40) {$\varphi(s,Y)$};
\node[flowblue,anchor=south,fill=white,inner sep=2pt] at (4.3,0.74) {increasing $s$};
\node[anchor=west] at (8.12,0.20) {$Y^\alpha$ fixed};
\end{tikzpicture}
\caption{Local coordinates adapted to a continuous symmetry. The shaded transverse surface $\Sigma$
is chosen to have $s=0$. A point on $\Sigma$, labeled by $Y^\alpha$, selects one symmetry
trajectory. Following that trajectory through parameter $s$ reaches $\varphi(s,Y)$.
Thus $Y^\alpha$ stays fixed along the trajectory, while $s$ changes. The drawing is schematic; in general,
$\Sigma$ has one fewer dimension than the field space.}
\label{fig:adapted-coordinates}
\end{figure}

Let $s$ be the continuous parameter of the symmetry transformation, with $s=0$ at a chosen
initial configuration. Following the transformation as $s$ varies traces a trajectory determined by
\begin{equation}
\frac{d\varphi^i(s)}{ds}=V^i[\varphi(s)].
\end{equation}
To label nearby trajectories, choose a small surface that each of them crosses once and assign
coordinates $Y^\alpha$ to its points. We take this surface to be $s=0$. Starting at one of its
points and following the
transformation for a parameter interval $s$ specifies a unique nearby configuration. The labels
$Y^\alpha$ identify the trajectory, while $s$ gives the position along it, as illustrated in Fig.~\ref{fig:adapted-coordinates}.
We can therefore use
\begin{equation}
\label{eq:3-3}
X^i=(s,Y^\alpha).
\end{equation}

In these coordinates the symmetry changes $s$ and leaves $Y^\alpha$ fixed. Equivalently, the
coordinate functions are defined by
\begin{equation}
\label{eq:3-4}
V[s]=1,
\qquad
V[Y^\alpha]=0.
\end{equation}
Here $V[f]=V^i\delta f/\delta\varphi^i$ is the derivative of $f$ along the symmetry trajectory.
These first-order equations, together with the values assigned on the chosen surface, determine
the adapted coordinates. In particular,
\begin{equation}
\delta s=\epsilon,\qquad \delta Y^\alpha=0,
\end{equation}
and the generator takes the simple form
\begin{equation}
\label{eq:3-5}
V=\frac{\partial}{\partial s}.
\end{equation}
Its components are constant, so both terms involving derivatives of $V$ in the Killing equation
vanish. If $\widetilde G_{ij}$ denotes the metric in the new coordinates, the remaining equation is
\begin{equation}
\label{eq:3-6}
\frac{\partial\widetilde G_{ij}}{\partial s}=0.
\end{equation}
The general local solution is therefore
\begin{equation}
\label{eq:3-7}
\widetilde G_{ij}
=
\widetilde G_{ij}(Y).
\end{equation}
Symmetry has removed the dependence on the coordinate along its trajectories, but it leaves the
dependence on the invariant coordinates undetermined. For a symmetric metric, this gives
\begin{equation}
\label{eq:3-8}
ds_{\mathcal F}^2
=
A(Y)\,ds^2
+
2B_\alpha(Y)\,ds\,dY^\alpha
+
C_{\alpha\beta}(Y)\,dY^\alpha dY^\beta,
\end{equation}
with $C_{\alpha\beta}=C_{\beta\alpha}$. The functions $A$, $B_\alpha$, and $C_{\alpha\beta}$
are still arbitrary at this stage. In particular, invariance does not require the mixed terms to
vanish. Such terms describe a coupling between displacements along a trajectory and displacements
between trajectories.

Positivity now restricts these functions. A displacement with $dY^\alpha=0$ requires $A>0$.
Completing the square then gives
\begin{equation}
ds_{\mathcal F}^2
=A\left(ds+\frac{B_\alpha}{A}dY^\alpha\right)^2
+\left(C_{\alpha\beta}-\frac{B_\alpha B_\beta}{A}\right)dY^\alpha dY^\beta.
\end{equation}
For any $dY^\alpha$, the first square can be set to zero by choosing $ds$. The second quadratic
form must therefore be positive for every nonzero $dY^\alpha$. Together with $A>0$, this is also
sufficient for positivity of the full metric. We obtain
\begin{equation}
\label{eq:3-9}
A>0,\qquad C_{\alpha\beta}-\frac{B_\alpha B_\beta}{A}>0.
\end{equation}
The matrix inequality refers to positive definiteness in the $Y$ directions. It constrains the
mixed components without forcing them to be zero.

Once these conditions are imposed, the metric can be returned to the original fields by the usual
tensor transformation law,
\begin{equation}
\label{eq:3-10}
G_{ij}(\varphi)
=
\frac{\partial X^k}{\partial\varphi^i}
\frac{\partial X^l}{\partial\varphi^j}
\widetilde G_{kl}(X(\varphi)).
\end{equation}
The Killing equation is tensorial, so the reconstructed metric is invariant under the original
transformation. Its field dependence can nevertheless be nontrivial. That dependence is carried
both by the arbitrary functions of $Y$ and by the derivatives of the coordinate transformation.
Thus, a simple translation in adapted coordinates can produce a complicated-looking invariant
metric in the fields used to write the action.

This return to the original fields is also needed to check regularity. The construction assumed
$V\ne0$ and need not give valid coordinates at a fixed point of the symmetry. For a complex
scalar, for example, phase rotations become translations of the polar angle, but the angle is
undefined at the origin. A singular polar component can still represent a smooth Cartesian
metric. We must check the latter before deciding whether a candidate is admissible on the full
field domain. If one coordinate patch is insufficient, the metrics in overlapping patches must
describe the same tensor.

For several generators, the procedure is applied successively. One first adapts coordinates to a
convenient generator and then imposes the remaining Killing equations on the functions that survive.
We cannot generally turn all generators into coordinate translations at once, because coordinate
derivatives commute whereas the symmetry generators need not. Nevertheless, solving even one
generator in adapted coordinates can substantially simplify the remaining equations, as the
$O(3)$ example will demonstrate.

\subsection{Existence of invariant metrics and realization of invariant measures}
\label{sec:3-3}

The local construction leaves two questions open. A metric that is regular near one trajectory
may fail to extend over the full field domain. Moreover, even a globally invariant density need
not make a particular metric invariant. For compact symmetry groups, both issues can be addressed
by averaging over the group. This also explains why the stronger Killing condition need not
exclude any invariant densities.

We formulate the argument on a finite-dimensional configuration space $\mathcal F_\Lambda$ of
dimension $N>0$, and denote the compact symmetry group by $K$. We assume that $K$ acts smoothly
and that the field domain admits a smooth positive-definite metric.\footnote{More precisely,
$\mathcal F_\Lambda$ is taken to be a smooth, Hausdorff, second-countable manifold. These standard
manifold assumptions ensure the existence of such a metric. The manifold itself need not be
compact, and the group action may have fixed points.}
Begin with any such metric $G^{(0)}$. A group element $k\in K$ sends a field configuration
$\varphi$ to $k\varphi$. The corresponding transformed metric, denoted $k^*G^{(0)}$, is the
metric at $k\varphi$ expressed back in the original field coordinates. This operation is the
pullback, with components
\begin{equation}
(k^*G^{(0)})_{ij}(\varphi)
=\frac{\partial(k\varphi)^l}{\partial\varphi^i}
\frac{\partial(k\varphi)^m}{\partial\varphi^j}
G^{(0)}_{lm}(k\varphi).
\end{equation}
We now average these metrics over all symmetry transformations. The integration weight $dk$ is
chosen so that relabeling every transformation by the same group multiplication leaves the
average unchanged, and is normalized by $\int_K dk=1$. Such a weight exists for a compact group.
The averaged metric is
\begin{equation}
\label{eq:3-11}
\overline G=\int_K dk\,k^*G^{(0)}.
\end{equation}
Applying a further group transformation to the average only relabels the integration variable
$k$, so $\overline G$ is invariant. It is also smooth and positive definite, since every metric
in the average assigns a positive squared length to each nonzero tangent vector. The averaging
construction therefore supplies a global invariant metric, including at fixed points where
adapted coordinates may fail \cite{Lee2018}.

This metric already defines one invariant measure. To obtain a prescribed invariant measure,
suppose we are instead given the smooth, strictly positive invariant density
\begin{equation}
\label{eq:3-12}
d\mu_\rho
=
\rho(\varphi)\,d^N\varphi.
\end{equation}
The averaged metric has its own invariant density,
\begin{equation}
\label{eq:3-13}
d\mu_{\overline G}=\overline\rho(\varphi)\,d^N\varphi,
\end{equation}
where
\begin{equation}
\label{eq:averaged-density}
\overline\rho=\sqrt{\det\overline G}.
\end{equation}
The ratio
\begin{equation}
\label{eq:invariant-density-ratio}
f(\varphi)=\frac{\rho(\varphi)}{\overline\rho(\varphi)},
\end{equation}
is a positive invariant scalar. The coordinate Jacobians cancel in this ratio, and group
invariance follows because both measures are invariant. We can therefore use $f$ to adjust the
volume of $\overline G$ without changing its symmetry. Multiplying a metric in $N$ dimensions by
a positive scalar $\lambda$ multiplies its volume density by $\lambda^{N/2}$. The required choice
is consequently
\begin{equation}
\label{eq:3-14}
G_{ij}
=
\left(
\frac{\rho}{\overline\rho}
\right)^{2/N}
\overline G_{ij}.
\end{equation}
The rescaled metric is still positive definite and invariant, while
\begin{equation}
\label{eq:3-15}
\sqrt{\det G}
=
\frac{\rho}{\overline\rho}
\sqrt{\det\overline G}
=
\rho.
\end{equation}
Thus every smooth positive invariant density has an invariant metric realization under these
assumptions. We stress what this establishes. Requiring an invariant metric is stronger than
requiring a given metric's volume to be invariant, but it excludes no smooth positive invariant
density when we are free to choose the metric. It does not select a unique geometry for that
density.

The freedom to choose the metric is essential here. If locality or a particular derivative
expansion is imposed as an additional requirement, the rescaling must preserve it. For example,
on a lattice the factor $(\rho/\overline\rho)^{2/N}$ may depend on fields at every site. Even when
the original metric has independent blocks at each site, the rescaled blocks can acquire this
global field dependence. The argument therefore does not establish the same result within every
restricted class of local metrics. It also does not cover singular or vanishing densities, or
general noncompact symmetry groups.

For the scalar theories considered below, the argument can be applied directly to the
finite-dimensional target space. In that setting it concerns the density for the field values at
one point and requires no spacetime discretization. Passing from these pointwise densities to a
functional measure still requires the regularization discussed in Sec.~\ref{sec:2-2}.

\subsection{Remaining freedom and effective field theory}
\label{sec:3-4}

The existence of an invariant metric does not yet specify which metric to use. To make the
remaining freedom manageable, we must choose the class of metrics appropriate to the problem.
For scalar fields, a useful starting point is the ultralocal form
\begin{equation}
\label{eq:3-16}
G_{Ix,Jy}[\varphi]
=
g_{IJ}(\varphi(x))\,\delta(x-y).
\end{equation}
The delta distribution couples variations only at the same spacetime point. For internal
transformations acting pointwise on the fields, the Killing equations then reduce to equations
for the target-space tensor $g_{IJ}$. We can then organize their
solutions by identifying invariant symmetric tensor structures $\mathcal T^{(\alpha)}_{IJ}$ and
writing
\begin{equation}
\label{eq:3-17}
g_{IJ}(\varphi)
=
\sum_\alpha
c_\alpha\,\mathcal T^{(\alpha)}_{IJ}(\varphi),
\end{equation}
where
\begin{equation}
\mathcal L_{V_A}\mathcal T^{(\alpha)}=0.
\end{equation}
For fixed tensor structures, the coefficients $c_\alpha$ describe the remaining choices. They may also be
functions of invariant field combinations, since multiplying an invariant tensor by an invariant
scalar preserves the symmetry. Positivity and regularity restrict these coefficients or
functions further.

This organization resembles the construction of an effective Lagrangian. If the theory has a
characteristic scale $M$ and a specified expansion regime, the allowed tensors and coefficient
functions can be expanded in powers of the fields or derivatives relative to that scale. At a
given order, the functional freedom is then represented by a finite set of coefficients. The
Killing equations themselves do not require this truncation, however, and may be solved for the
full functions when that is more useful. Metrics coupling different spacetime points can also be
considered, but their locality and quantum consistency require additional analysis.

Before assigning physical meaning to any coefficient, we must compute the volume density. The
functional integral depends only on that density when the metric is used solely to define the
measure. Distinct metrics with the same determinant therefore describe the same prescription,
even if their curvatures differ. The freedom in the metric can consequently be larger than the
freedom in the measure. In contrast, different invariant densities can change the quantum theory
when the action and the other defining data are held fixed.

The scalar examples now let us see these distinctions explicitly. The sphere will illustrate how
the full symmetry can remove the functional freedom, while the complex scalar will retain both
different densities and different metrics with the same density. Once those possibilities are
identified, we can ask in Sec.~\ref{sec:5} how independent quantization data and physical
consistency constrain them.

\section{Scalar applications}
\label{sec:4}

We now apply the construction to two scalar theories whose symmetry orbits have different
structures. Rotations can move any point of the sphere to any other point, whereas phase rotations
of a complex scalar leave its modulus fixed. We will see how this difference determines whether
arbitrary functions survive the Killing equations, and then examine which of those functions
actually enter the measure. In both examples we work with ultralocal metrics obtained from a
smooth target-space metric at each spacetime point.

\subsection{The nonlinear \texorpdfstring{$O(3)$}{O(3)} sigma model}
\label{sec:4-1}

Consider the nonlinear $O(3)$ sigma model, described by three real scalar fields $n^A(x)$, $A=1,2,3$, subject to
\begin{equation}
\label{eq:4-1}
n^A(x)n^A(x)=1.
\end{equation}
The allowed field values lie on the unit sphere $S^2$. Rotations act linearly on these constrained
components through $R\in SO(3)$,
\begin{equation}
\label{eq:4-2}
n^A(x)\longrightarrow R^A{}_B n^B(x),
\end{equation}
but we need two independent coordinates to write the measure without the constraint. We choose
stereographic coordinates $\pi^I$, $I=1,2$, and set $r^2=(\pi^1)^2+(\pi^2)^2$, so that
\begin{equation}
\label{eq:4-3}
n^A(\pi)
=
\left(
\frac{2\pi^1}{1+r^2},
\frac{2\pi^2}{1+r^2},
\frac{1-r^2}{1+r^2}
\right).
\end{equation}
These two coordinates cover the sphere except for one pole at $r^2 \to \infty$. Their values are unconstrained within this patch, but rotations of
$n^A$ induce nonlinear transformations of $\pi^1$ and $\pi^2$.

Those transformations can be obtained by varying Eq.~\eqref{eq:4-3} under an infinitesimal
rotation of $n^A$. For example, $\delta n=(-n^2,n^1,0)\delta\alpha$ and
$\delta n=(n^3,0,-n^1)\delta\alpha$ give the generators
\begin{equation}
\label{eq:4-4}
K_3=-\pi^2\frac{\partial}{\partial\pi^1}
+\pi^1\frac{\partial}{\partial\pi^2},
\end{equation}
and
\begin{equation}
\label{eq:4-5}
K_2=
\frac{1+(\pi^1)^2-(\pi^2)^2}{2}\frac{\partial}{\partial\pi^1}
+\pi^1\pi^2\frac{\partial}{\partial\pi^2}.
\end{equation}
The third generator is obtained from their commutator. It is sufficient to impose the Killing
equations for $K_2$ and $K_3$, since the commutator of two metric-preserving transformations also
preserves the metric. This fixes invariance under the connected group $SO(3)$; the resulting
metric will also respect the reflections in $O(3)$.

The need for a nontrivial density is already visible in these transformation laws. The first
generator is an ordinary planar rotation and preserves $d\pi^1\,d\pi^2$. The second has divergence
\begin{equation}
\label{eq:4-6}
\partial_IK_2^I=2\pi^1,
\end{equation}
and therefore changes the flat coordinate volume. A measure invariant under all rotations must
compensate this Jacobian. We will obtain the required density by solving for the metric, without
using a kinetic action to choose it in advance.

\subsubsection{Construction of the invariant metric}

Let $g_{IJ}(\pi)$ be a smooth positive-definite target-space metric satisfying
\begin{equation}
\label{eq:4-7}
\mathcal L_{K_A}g_{IJ}=0
\end{equation}
for the rotation generators. To impose the $K_3$ equation first, introduce
\begin{equation}
\pi^1
=r\cos\theta,\qquad \pi^2=r\sin\theta.
\end{equation}
Then $K_3=\partial_\theta$, and its Killing equation removes all $\theta$ dependence. As in
Sec.~\ref{sec:3-2}, the most general remaining line element is
\begin{equation}
\label{eq:4-8}
ds_g^2
=
U(r)\,dr^2
+
2H(r)\,dr\,d\theta
+
W(r)\,d\theta^2.
\end{equation}
The three functions $U$, $H$, and $W$ must now satisfy the Killing equation for the $K_2$ generator. Expressing
$K_2$ in the same coordinates gives
\begin{equation}
\label{eq:4-9}
K_2=
\frac{1+r^2}{2}\cos\theta\,\partial_r
+
\frac{r^2-1}{2r}\sin\theta\,\partial_\theta.
\end{equation}
Substitution into $\mathcal L_{K_2}g=0$ produces separate coefficients of $\sin\theta$ and
$\cos\theta$, each of which must vanish. In the $\theta\theta$ component, the sine coefficient
is $-(1+r^2)H$, so $H=0$. The $rr$ component then gives
$(1+r^2)U'+4rU=0$, and the $r\theta$ component gives $W=r^2U$. Hence the independent conditions
reduce to
\begin{equation}
\label{eq:4-10}
H(r)=0,
\qquad
\frac{d}{dr}\left[(1+r^2)^2U(r)\right]=0,
\qquad
W(r)=r^2U(r).
\end{equation}
Integrating the equation for $U$ and using the relation for $W$, we find
\begin{equation}
\label{eq:4-11}
U(r)=\frac{4C}{(1+r^2)^2},
\qquad
W(r)=\frac{4Cr^2}{(1+r^2)^2},
\end{equation}
where $C$ is an integration constant and positivity requires $C>0$. These functions also satisfy the remaining component equations.
The metric is therefore
\begin{equation}
\label{eq:4-12}
ds_g^2
=
\frac{4C}{(1+r^2)^2}
\left(dr^2+r^2d\theta^2\right),
\end{equation}
or, in the original stereographic coordinates,
\begin{equation}
\label{eq:4-13}
g_{IJ}(\pi)
=
\frac{4C}{(1+r^2)^2}\delta_{IJ}.
\end{equation}
This is the round metric on $S^2$ with squared radius $C$. The second rotation has removed all
three arbitrary functions left by the first, leaving only an overall scale.

We can understand this uniqueness without coordinates as well. The rotations preserving one point
of the sphere act as all ordinary rotations of its tangent plane. An inner product invariant
under them must assign the same length scale in every tangent direction. Since $SO(3)$ can move
that point to any other point, the inner product there determines the metric everywhere. This
argument also makes the scope of the result clear. It fixes the target-space metric, and hence its
ultralocal lift; it does not classify general configuration-space metrics coupling fields at
different spacetime points.

\subsubsection{Global regularity and the invariant measure}

The local solution must still be checked at the pole omitted by stereographic coordinates. Set
$\eta^I=\pi^I/r^2$ in a patch around that pole. Transforming Eq.~\eqref{eq:4-13} gives
\begin{equation}
\label{eq:4-14}
ds_g^2
=
\frac{4C}{(1+\eta^J\eta^J)^2}\,d\eta^I d\eta^I.
\end{equation}
The same form is recovered, now smooth and nondegenerate at $\eta=0$ ($r^2\to \infty$). Thus the apparent endpoint
of the original chart is not a singularity of the metric.

The geometry identified by these two patches has Gaussian and scalar curvatures
\begin{equation}
\label{eq:4-15}
\mathcal K=\frac1C,
\qquad
\mathcal R=\frac2C.
\end{equation}
In particular, it is intrinsically curved. Indeed, the Gauss--Bonnet theorem prevents a globally
smooth flat Riemannian metric on $S^2$. The invariant measure is nevertheless obtained directly
from the determinant, which in the stereographic patch gives
\begin{equation}
\label{eq:4-16}
d\mu_g
=
\frac{4C}{(1+r^2)^2}\,d^2\pi.
\end{equation}
Integrating this expression, for example using $d^2\pi=r\,dr\,d\theta$, yields the expected
spherical volume
\begin{equation}
\label{eq:4-17}
\int_{S^2}d\mu_g=4\pi C.
\end{equation}

\noindent To check that this density resolves the Jacobian problem above, apply the nonlinear generator
$K_2$ to its logarithm. One obtains
\begin{equation}
K_2^I\partial_I\ln\left[\frac{4C}{(1+r^2)^2}\right]=-2\pi^1,
\end{equation}
which cancels the divergence in Eq.~\eqref{eq:4-6}. Consequently,
\begin{equation}
\label{eq:4-18}
\partial_I\left(\sqrt{\det g}\,K_2^I\right)=0,
\end{equation}
as required by the measure-invariance condition in Eq.~\eqref{eq:2-14}. We have recovered the standard spherical measure
\cite{Ketov2000} from the symmetry transformations and the field domain. The overall constant
changes only the normalization, while the field-dependent factor is required to compensate the
nonlinear coordinate Jacobian.

\subsection{The complex scalar with global \texorpdfstring{$U(1)$}{U(1)} symmetry}
\label{sec:4-2}

For the sphere, rotations relate all target-space points and leave no invariant radial coordinate.
The complex scalar behaves differently. A phase rotation moves the field along a circle while
leaving its modulus fixed, so invariant functions of the modulus can remain in the metric. This
provides a simple setting in which to identify the freedom that symmetry alone cannot remove.

For definiteness, take a massive complex scalar $\phi$ with $m^2>0$ and Euclidean action
\begin{equation}
\label{eq:4-19}
S[\phi,\phi^*]
=
\int d^4x\,
\left(
\partial_\mu\phi^*\partial^\mu\phi
+m^2\phi^*\phi
\right).
\end{equation}
Its usual canonical measure is known. Here we deliberately leave the measure unspecified to test
how much of that prescription follows from symmetry alone. The relevant global transformation is
\begin{equation}
\label{eq:4-20}
\phi(x)\longrightarrow e^{i\alpha}\phi(x),
\qquad
\phi^*(x)\longrightarrow e^{-i\alpha}\phi^*(x),
\end{equation}
with constant parameter $\alpha$. As in the sphere example, we restrict to an ultralocal metric,
\begin{equation}
\label{eq:4-21}
G_{Ix,Jy}[\phi]
=
g_{IJ}(\phi(x),\phi^*(x))
\delta^{(4)}(x-y),
\end{equation}
where $I,J$ label the two independent real field components. The functional Killing equation then
reduces to the equation for $g_{IJ}$ at each spacetime point. This reduction follows from the
ultralocal form of the metric. It does not promote the global symmetry of the action to a local
gauge symmetry.

\subsubsection{Construction of the invariant metric}

To solve the pointwise equation, choose the phase as the coordinate along the symmetry orbit and
the squared modulus as its invariant label,
\begin{equation}
\label{eq:4-22}
\phi
=\sqrt{Y}\,e^{is},
\end{equation}
where
\begin{equation}
\label{eq:complex-modulus}
Y
=\phi^*\phi.
\end{equation}
The transformation is $s\mapsto s+\alpha$, $Y\mapsto Y$, with generator
$V=\partial_s$. The general local invariant metric therefore has the form
\begin{equation}
\label{eq:4-23}
ds_g^2
=
A(Y)\,ds^2
+
2B(Y)\,ds\,dY
+
C(Y)\,dY^2,
\end{equation}
where $A$, $B$, and $C$ are functions of $Y$. This solves the Killing equation wherever the phase
is defined, but it does not yet ensure regularity at $\phi=0$ when returning to original coordinates. To impose that condition, we
introduce the real components $\varphi^I$, $I=1,2$,
\begin{equation}
\label{eq:4-24}
\phi
=\frac{\varphi^1+i\varphi^2}{\sqrt2},
\end{equation}
so that
\begin{equation}
\label{eq:real-modulus}
Y=\frac12\varphi^I\varphi^I,
\end{equation}
and the symmetry becomes an ordinary rotation,
\begin{equation}
\label{eq:4-25}
\delta_\alpha\varphi^I=\alpha T^I{}_J\varphi^J,
\end{equation}
where the generator has components
\begin{equation}
\label{eq:u1-generator}
T^I{}_J=\begin{pmatrix}0&-1\\1&0\end{pmatrix}.
\end{equation}
At a nonzero field value, write $r=\sqrt{\varphi^I\varphi^I}=\sqrt{2Y}$ and introduce the unit vectors
$\hat r=\varphi/r$ and $\hat\theta=T\varphi/r$. They form an orthonormal basis of the real field plane.
A symmetric two-dimensional tensor has three independent components in this basis, so it can be
written as
\begin{equation}
g_{IJ}=p(Y)\hat r_I\hat r_J+q(Y)\hat\theta_I\hat\theta_J
+h(Y)(\hat r_I\hat\theta_J+\hat\theta_I\hat r_J).
\end{equation}
Here $p$, $q$, and $h$ are its radial, tangential, and mixed components. Rotations carry the
basis into itself at the rotated point, so invariance requires these coefficients to depend
only on $Y$.

To express the same tensor in Cartesian components, use
$\hat\theta_I\hat\theta_J=\delta_{IJ}-\hat r_I\hat r_J$. The tangential term can then be combined
with the radial one, giving $a=q$, $b=(p-q)/(2Y)$, and $c=h/(2Y)$. Hence the general invariant
metric away from the origin has the form
\begin{equation}
\label{eq:4-26}
g_{IJ}(\varphi)=a(Y)\delta_{IJ}+b(Y)\varphi_I\varphi_J
+c(Y)\bigl[\varphi_I(T\varphi)_J+(T\varphi)_I\varphi_J\bigr].
\end{equation}
This also provides a convenient way to impose smoothness at the origin. There, rotational
invariance allows only a multiple of $\delta_{IJ}$. For a smooth invariant tensor, the difference
$p-q$ and the mixed component $h$ vanish at least as $r^2=2Y$, and their quotients by $2Y$
extend smoothly as functions of $Y$. Thus the smooth Cartesian metrics are obtained by taking
$a$, $b$, and $c$ smooth on $Y\geq0$. Conversely, every such choice makes
Eq.~\eqref{eq:4-26} smooth, because its tensor factors are polynomial in the real fields.

We can now relate this regular Cartesian form to the phase--modulus solution. Contracting
Eq.~\eqref{eq:4-26} with $\hat r$ and $\hat\theta$ gives
\begin{equation}
\label{eq:u1basis}
g_{(\hat r,\hat\theta)}=
\begin{pmatrix}a+2Yb&2Yc\\2Yc&a\end{pmatrix}.
\end{equation}
The matrix entries refer to unit radial and tangential displacements, whereas the coordinates
in Eq.~\eqref{eq:4-23} are $Y$ and the phase $s$. A field displacement is
\begin{equation}
d\varphi^I=\hat r^I\,dr+\hat\theta^I\,r\,ds,
\end{equation}
so the corresponding line element is
\begin{equation}
ds_g^2=(a+2Yb)\,dr^2+4Yc\,dr\,r\,ds+a r^2\,ds^2.
\end{equation}
Using $r^2=2Y$ and $r\,dr=dY$, we can read off the coefficients of $ds^2$, $2\,ds\,dY$,
and $dY^2$,
\begin{equation}
A=2Ya,\qquad B=2Yc,\qquad C=\frac{a+2Yb}{2Y}.
\end{equation}
These relations explain why a regular Cartesian metric can have a divergent component in
phase--modulus coordinates. Even the flat choice $a=1$, $b=c=0$ gives $C=1/(2Y)$, because
$dr^2=dY^2/(2Y)$. The divergence reflects the failure of these coordinates at the origin,
not a singularity of the Cartesian metric.

The Cartesian form also makes positivity straightforward to test. Its determinant is
\begin{equation}
\label{eq:4-27}
\det g
=
a(Y)\left[a(Y)+2Yb(Y)\right]
-4Y^2c^2(Y),
\end{equation}
and the two-dimensional matrix is positive definite precisely when
\begin{equation}
\label{eq:4-28}
a(Y)>0,
\qquad
a(Y)\left[a(Y)+2Yb(Y)\right]-4Y^2c^2(Y)>0.
\end{equation}
At the origin, the terms containing $\varphi$ vanish, leaving
\begin{equation}
\label{eq:4-29}
g_{IJ}(0)=a(0)\delta_{IJ}.
\end{equation}
Smooth $a$, $b$, and $c$ with $a(0)>0$ therefore give a regular positive metric near the origin;
Eq.~\eqref{eq:4-28} must still hold throughout the rest of the integration domain. This is why a
solution written only in phase and modulus variables cannot be accepted without checking its
Cartesian extension.

Before turning to the measure, we note one further distinction between the symmetry of the metric
and that of its determinant. The classical action also admits charge conjugation,
$\phi\mapsto\phi^*$, which reflects the real field plane. The tensor multiplying $c(Y)$ in Eq.~\eqref{eq:4-26}
changes sign under this reflection, so a metric with nonzero $c$ need not preserve it. However,
Eq.~\eqref{eq:4-27} depends on $c$ only through $c^2$. Its volume density therefore preserves the
full $O(2)$ symmetry even when the metric itself preserves only $SO(2)\simeq U(1)$.

\subsubsection{Invariant measures and metric nonuniqueness}

Having imposed positivity and regularity, we can read off the measure,
\begin{equation}
\label{eq:4-30}
d\mu_g
=
\rho(Y)\,d\varphi^1d\varphi^2,
\end{equation}
with
\begin{equation}
\label{eq:4-31}
\rho(Y)
=
\sqrt{
a(Y)\left[a(Y)+2Yb(Y)\right]
-4Y^2c^2(Y)
}.
\end{equation}
Only this combination of the three metric functions enters the density. Conversely, suppose a
smooth positive invariant density $\tilde\rho$ is given. The simple metric,
\begin{equation}
\label{eq:4-32}
g_{IJ}(\varphi)=\tilde\rho(Y)\delta_{IJ},
\end{equation}
is invariant and positive definite, and in two target-space dimensions it satisfies
\begin{equation}
\label{eq:4-33}
\sqrt{\det g}=\tilde\rho(Y).
\end{equation}
Thus every such pointwise density has a regular invariant metric realization, in agreement with
Sec.~\ref{sec:3-3}. The construction leaves one arbitrary positive density function, even though
the general metric contains three functions.

The extra freedom in the metric is not merely a change of notation. It can relate geometries with
different curvatures that define exactly the same measure. To see this explicitly, choose $u>0$ and set
\begin{equation}
\label{eq:4-34}
a(Y)=1+uY,\quad 
b(Y)=-\frac{u(2+uY)}{2(1+uY)},\quad 
c(Y)=0.
\end{equation}
For $c=0$, the radial and tangential eigenvalues of $g_{IJ}$ are $a+2Yb$ and $a$. Here they are
$1/(1+uY)$ and $1+uY$, respectively, so both are positive and their product is
\begin{equation}
\label{eq:4-35}
\det g=1.
\end{equation}
The volume density is therefore the same as for the flat Cartesian metric. To compare the
geometries themselves, write the line element in polar coordinates, with $\theta=s$ denoting
the same phase as in Eq.~\eqref{eq:4-22},
\begin{equation}
\label{eq:4-36}
ds_g^2
=
\frac{dr^2}{1+ur^2/2}
+
\left(1+\frac{ur^2}{2}\right)r^2d\theta^2.
\end{equation}
For a rotational metric $E(r)dr^2+F(r)d\theta^2$, the Gaussian curvature is
\begin{equation}
\label{eq:radialcurvature}
\mathcal K=-\frac{1}{2\sqrt{EF}}\frac{d}{dr}\left(\frac{F^{\prime}}{\sqrt{EF}}\right).
\end{equation}
The formula follows from $\mathcal K=-(d^2\sqrt F/d\ell^2)/\sqrt F$, where
$d\ell=\sqrt E\,dr$ is proper radial distance. In the present case $\sqrt{EF}=r$ and
$F=r^2+ur^4/2$, which give
\begin{equation}
\label{eq:4-37}
\mathcal K=-2u.
\end{equation}
The metric is consequently curved, although its volume element is
\begin{equation}
d\mu_g=d\varphi^1d\varphi^2.
\end{equation}
It defines the same integration measure as the Euclidean metric. We stress that this equivalence
concerns the use of the metric through its determinant. A construction that also uses its
connection or curvature would require a separate comparison.

To obtain a different measure, we must change the determinant itself. A simple invariant choice is
\begin{equation}
\label{eq:4-38}
g_{IJ}
=
\delta_{IJ}
+
\frac{\kappa}{M^2}\varphi_I\varphi_J,
\end{equation}
where $M$ is a mass scale and $\kappa$ is dimensionless in four spacetime dimensions. Its
tangential eigenvalue is one and its radial eigenvalue is $1+2\kappa Y/M^2$, giving
\begin{equation}
\label{eq:4-39}
\det g
=
1+\frac{2\kappa Y}{M^2}.
\end{equation}
For $\kappa\geq0$, the metric is regular and positive definite on the whole field plane. Its
measure is
\begin{equation}
\label{eq:4-40}
d\mu_g
=
\sqrt{1+\frac{2\kappa Y}{M^2}}\,
d\varphi^1d\varphi^2.
\end{equation}
The density now depends on $\kappa$, which the $U(1)$ symmetry does not determine. Unlike the
parameter $u$ in the unit-determinant example, this parameter can affect the functional integral
when the action is held fixed.

These examples also give a concrete interpretation of the EFT parametrization in
Sec.~\ref{sec:3-4}. With the usual four-dimensional scalar-field dimensions, $[Y]=[M]^2$ and
$[u]=[M]^{-2}$. General coefficient functions in Eq.~\eqref{eq:4-26} can be expanded in powers of
$Y/M^2$ in a suitable field-amplitude regime. Such an expansion organizes the freedom left by the
symmetry; it does not turn every metric coefficient into an independent parameter of the
measure. That distinction is decided only after taking the determinant.

\subsection{From invariant target-space metrics to functional measures}
\label{sec:4-3}

The preceding calculations concern the field values at one spacetime point. To obtain the
functional measure, we use the same target-space metric independently at every point. In kernel
notation this ultralocal lift is
\begin{equation}
\label{eq:4-45}
G_{Ix,Jy}[\varphi]=g_{IJ}(\varphi(x))\delta^{(d)}(x-y).
\end{equation}
With finitely many spacetime points, this is a block-diagonal metric and its determinant is the
product of the determinants of its blocks, apart from field-independent regulator factors. The
corresponding continuum notation for the complex scalar is therefore
\begin{equation}
\label{eq:4-41}
d\mu_G[\varphi]
=\prod_x\left[d\varphi^1(x)d\varphi^2(x)\,\rho(Y(x))\right],
\end{equation}
where $Y(x)=\varphi^I(x)\varphi^I(x)/2$. Each factor is invariant under rotations of the field at that
point, and their product is consequently invariant under the global $U(1)$ transformation. As in
Sec.~\ref{sec:2-2}, the functional product is understood with a consistent regularization.

For the metric in Eq.~\eqref{eq:4-38}, this construction gives
\begin{equation}
\label{eq:4-42}
d\mu_G[\varphi]
=\prod_x\left[d\varphi^1(x)d\varphi^2(x)
\sqrt{1+\frac{2\kappa Y(x)}{M^2}}\right].
\end{equation}
The same procedure applied to the spherical target space gives
\begin{equation}
\label{eq:4-43}
d\mu_G[\pi]
=\prod_x\left[\frac{4C\,d^2\pi(x)}{[1+\pi^I(x)\pi^I(x)]^2}\right].
\end{equation}
Here the field-dependent density is fixed up to normalization, whereas the complex-scalar density
maintains the freedom described above. In either case, the measure combines with an invariant action
to define
\begin{equation}
\label{eq:4-44}
Z=\int d\mu_G\,e^{-S/\hbar},
\end{equation}
with field-independent normalization factors suppressed. Provided the integration domain is also
preserved, the measure introduces no additional symmetry breaking. We can now ask what else is
required to interpret the remaining measure freedom as part of a quantum theory.

\section{Quantum interpretation and physical constraints}
\label{sec:5}

\subsection{Ward identities and measure-dependent correlation functions}
\label{sec:5-1}

The connection between the geometric construction and quantum symmetry can be made explicit through the Ward identities. Their usual derivation relies on a change of integration variables under which the complete measure is invariant. Although the flat coordinate element is invariant under field-independent translations, a symmetry transformation may depend on the fields and have a nontrivial Jacobian. In that case, the density cannot be omitted from the symmetry argument. As established in Sec.~\ref{sec:2-3}, its variation must compensate the coordinate Jacobian for the full measure to remain invariant.

The nonlinear $O(3)$ model provides an example of this compensation. In stereographic coordinates, the rotation generated by $K_2$ has coordinate divergence $\partial_I K_2^I=2\pi^1$, whereas the spherical density satisfies $K_2^I\partial_I\ln\rho_{S^2}=-2\pi^1$. The two contributions cancel, leaving the full spherical volume unchanged. The density is therefore required by the symmetry in these coordinates, even though the transformation is a symmetry of the classical action. This is not an anomalous obstruction to quantization, since an invariant measure is explicitly available. Rather, it shows why invariance of the coordinate volume alone cannot be assumed in deriving the Ward identities.

To follow this cancellation into the current identity, we use the full functional density $\rho_G[\varphi]$ introduced in Sec.~\ref{sec:2-2}, so that $d\mu_G[\varphi]=\rho_G[\varphi]\mathcal D\varphi$. We denote normalized averages with this measure by $\langle\cdot\rangle_G$. For the point transformations and ultralocal measures considered in our scalar examples, each target-space volume element is invariant independently. We may consequently let the symmetry parameter become a smooth function $\alpha(x)$ of compact support without changing the measure, although the action is generally invariant only for constant $\alpha$.

The variation of the action under this localized transformation contains derivatives of $\alpha$, whose coefficient defines the Noether current $j^\mu$. After integration by parts, it takes the form

\begin{equation}
\label{eq:approved-20261117-5-1}
\delta_\alpha S
=
-\int d^dx\,\alpha(x)\partial_\mu j^\mu(x).
\end{equation}

\noindent The density and the coordinate integration element need not be separately invariant under the same transformation. For the full density introduced in Sec.~\ref{sec:2-2}, write

\begin{equation}
\label{eq:approved-20261117-5-2}
\delta_\alpha\ln\rho_G[\varphi]
=
\int d^dx\,\alpha(x)\mathcal B(x).
\end{equation}

\noindent The quantity $\mathcal B$ describes the density contribution to the change of variables. Invariance of the full measure requires the logarithm of the coordinate Jacobian to vary by the opposite amount. The two variations therefore cancel in the geometrically weighted integral. At zero external source, the change of variables leaves only the variation of the action, giving $\langle\delta_\alpha S\rangle_G=0$. Since $\alpha(x)$ is arbitrary, Eq.~\eqref{eq:approved-20261117-5-1} yields

\begin{equation}
\label{eq:approved-20261117-5-3}
\partial_\mu\langle j^\mu(x)\rangle_G=0.
\end{equation}

\noindent We can also see what changes when the density is omitted. Whenever the corresponding flat-measure integral is well defined on the same field domain, let $\langle\cdot\rangle_0$ denote its normalized expectations, with the action unchanged. The subscript distinguishes the integration measure and does not imply that the action is free. Without the density, the coordinate Jacobian is no longer compensated, and the same change of variables gives

\begin{equation}
\label{eq:approved-20261117-5-4}
0=
\left\langle
-\int d^dx\,\alpha(x)\mathcal B(x)
-\frac{1}{\hbar}\delta_\alpha S
\right\rangle_0.
\end{equation}

\noindent Using Eq.~\eqref{eq:approved-20261117-5-1} and the arbitrariness of $\alpha$, we obtain

\begin{equation}
\label{eq:approved-20261117-5-5}
\partial_\mu\langle j^\mu(x)\rangle_0
=
\hbar\langle\mathcal B(x)\rangle_0.
\end{equation}

\noindent The additional term is the contribution that the density cancels in the geometric integral. Thus, omitting a density required by the symmetry can change the current identity, even though the classical action has not changed. Even when $\langle\mathcal B\rangle_0$ happens to vanish in a particular state, the uncompensated Jacobian can still contribute to Ward identities with field insertions.

For the complex scalar in Cartesian coordinates, the situation is simpler. Phase rotations already preserve the flat coordinate measure, and every density $\rho(Y)$ is separately invariant because $Y=\varphi^I\varphi^I/2$ is unchanged. A nonconstant density is therefore allowed, but not required, by this symmetry. To obtain the corresponding current explicitly, consider

\begin{equation}
\label{eq:approved-20261117-5-6}
S[\varphi]
=
\int d^dx\,
\left[
\frac12\partial_\mu\varphi^I\partial^\mu\varphi^I
+U(Y)
\right],
\end{equation}

\noindent where $U(Y)=m^2Y$ recovers the free massive theory of Sec.~\ref{sec:4-2}. Under the localized rotation

\begin{equation}
\label{eq:approved-20261117-5-7}
\delta_\alpha\varphi^I(x)
=
\alpha(x)T^I{}_J\varphi^J(x),
\end{equation}

\noindent the potential does not vary, while the antisymmetry of $T$ cancels the terms in the kinetic variation proportional to $\alpha$. Only derivatives of the parameter remain, so

\begin{equation}
\label{eq:approved-20261117-5-8}
\delta_\alpha S
=
\int d^dx\,(\partial_\mu\alpha)j^\mu,
\end{equation}

\noindent with

\begin{equation}
\label{eq:approved-20261117-5-9}
j^\mu
=
\partial^\mu\varphi^I T_{IJ}\varphi^J.
\end{equation}

\noindent The same rotation has unit coordinate Jacobian, since $\operatorname{tr}T=0$, and leaves the geometric density $\rho_G[\varphi]$ invariant. Hence $\mathcal B=0$, and both geometric and flat expectations satisfy current conservation at zero source. The freedom in $\rho$ does not appear as a new term in the divergence equation, but it remains in the averaging of field configurations.

To express this result in the presence of field insertions, we return to the generating functional in Eq.~\eqref{eq:2-10}, with sources $J_I(x)$ coupled to the real components $\varphi^I(x)$. We denote expectations normalized by $Z[J]$ by $\langle\cdot\rangle_{G,J}$, omitting $J$ when the source vanishes.\footnote{We assume that the density does not grow so rapidly at large field values that it spoils convergence of the regulated functional integral.} The localized rotation now varies the source coupling as well as the action. Its source variation is $\int d^dx\,\alpha J_I T^I{}_J\varphi^J$, while the measure remains invariant. Combining this with Eq.~\eqref{eq:approved-20261117-5-1} in the change-of-variables identity gives

\begin{equation}
\label{eq:approved-20261117-5-10}
\partial_\mu\langle j^\mu(x)\rangle_{G,J}
=
-J_I(x)T^I{}_J
\langle\varphi^J(x)\rangle_{G,J}.
\end{equation}

\noindent This identity holds for every invariant density in the family. Differentiating with respect to the sources inserts fields and produces the usual contact terms, which express the symmetry variation of each insertion. Away from the insertion points, the current is conserved. The density therefore changes neither the form of the Ward identities nor the transformation laws they implement, although it can change the correlation functions that satisfy them.

That dependence can be displayed without performing the functional integral explicitly. At zero source, we can express the expectation of an observable $\mathcal O$ using the flat coordinate measure, with the full geometric density $\rho_G[\varphi]$ included in its weight. With the same action, variables, domain, and regulator in both descriptions, normalization gives the exact relation

\begin{equation}
\label{eq:approved-20261117-5-11}
\langle\mathcal O\rangle_G
=
\frac{
\langle\mathcal O\rho_G[\varphi]\rangle_0
}{
\langle\rho_G[\varphi]\rangle_0
}.
\end{equation}

\noindent The numerator accounts for the density in the integral containing the observable, while the denominator accounts for the corresponding change in the partition function. A field-independent density cancels between them. A field-dependent density need not cancel, since its value can be correlated with the observable.

For the square-root density of Eq.~\eqref{eq:4-40}, this dependence can be illustrated by a small-$\kappa$ expansion at a fixed regulator. The logarithm of the functional density is the regulated trace of the logarithm of its pointwise factor. To first order,

\begin{equation}
\label{eq:approved-20261117-5-12}
\ln\rho_G[\varphi]
=
\frac{\kappa}{M^2}\,\delta_\Lambda^{(d)}(0)
\int d^dx\,Y(x)
+O(\kappa^2).
\end{equation}

\noindent Here the coincident factor $\delta_\Lambda^{(d)}(0)$ is the regulated number of spacetime modes per unit volume; its ultraviolet interpretation will be discussed in Sec.~\ref{sec:5-4}. Substituting the expansion into both the numerator and denominator of Eq.~\eqref{eq:approved-20261117-5-11} gives

\begin{equation}
\label{eq:approved-20261117-5-13}
\langle\mathcal O\rangle_G
=\langle\mathcal O\rangle_0
+\frac{\kappa}{M^2}\,\delta_\Lambda^{(d)}(0)
\int d^dx\,
\left[
\langle\mathcal O Y(x)\rangle_0
-\langle\mathcal O\rangle_0\langle Y(x)\rangle_0
\right]
+O(\kappa^2).
\end{equation}

\noindent The subtraction arises from the normalization of the expectation value. The leading correction thus depends on the correlation between the observable and the invariant field combination entering the density. For example, choosing $\mathcal O=\varphi^I(x)\varphi^J(y)$ shows how the density can modify a two-field correlation function. Since $Y(x)$ is invariant under localized rotations, its insertion respects the same Ward identities. Such insertions can change the values of correlations without changing the symmetry relations among them.

The Ward identities therefore serve two complementary purposes in the present construction. They show how the geometric density ensures the required cancellation when the coordinate measure is not invariant, and they identify the symmetry constraints obeyed by every member of an invariant family. Those constraints do not generally fix the density, as the complex scalar illustrates. The comparison above keeps the action and observables unchanged; deciding whether two different densities describe distinct quantum theories also requires considering transformations that change these ingredients together. We turn to this question in the next subsection.

\subsection{Field redefinitions and the action--measure relation}
\label{sec:5-2}

In the preceding subsection, we found that different invariant densities can lead to different correlation functions even when they satisfy the same Ward identities. This comparison was made with the action and observables held fixed. However, a change of field variables also modifies the expression of the measure, without necessarily changing the quantum theory. Before assigning physical significance to the freedom identified in Sec.~\ref{sec:4}, we must therefore distinguish a genuine change in the integration prescription from a different description of the same functional integral.

Consider an invertible field redefinition $\varphi^i=\varphi^i(\Phi)$. As discussed in Sec.~\ref{sec:2-2}, the geometric measure is independent of the coordinates used to describe configuration space, provided the density is transformed together with the coordinate volume element. In terms of the functional density $\rho_G[\varphi]$, this transformation reads

\begin{equation}
\label{eq:approved-20261117-5-14}
\rho'_G[\Phi]
=
\rho_G[\varphi(\Phi)]
\left|
\operatorname{Det}
\frac{\delta\varphi}{\delta\Phi}
\right|.
\end{equation}

\noindent The action becomes $S'[\Phi]=S[\varphi(\Phi)]$, and the integration domain and field insertions must be expressed in the new variables as well. In particular, a source originally coupled to $\varphi^i$ must remain coupled to the same field expressed as a function of $\Phi$. When these changes are implemented consistently, the functional integral and the correlation functions of the original observables remain unchanged. This is the usual equivalence under a change of integration variables, understood with a common regularization \cite{Criado2019}.

For the $U(1)$-invariant scalar of Sec.~\ref{sec:4-2}, we can make this equivalence explicit by constructing coordinates in which the measure becomes flat. The original Cartesian field components $\varphi^I$, $I=1,2$, have the pointwise measure

\begin{equation}
\label{eq:approved-20261117-5-15}
d\mu_g
=
\rho(Y)\,d\varphi^1d\varphi^2,
\qquad
Y=\frac12\varphi^I\varphi^I.
\end{equation}

\noindent Since the density depends only on the invariant combination $Y$, we seek a new pair of Cartesian fields $\Phi^I$ obtained by changing the radial coordinate while leaving the phase unchanged. Polar coordinates provide a convenient way to construct this transformation. Writing

\begin{equation}
\label{eq:approved-20261117-5-16}
\varphi^1=r\cos\theta,
\qquad
\varphi^2=r\sin\theta,
\qquad
r=\sqrt{\varphi^I\varphi^I},
\end{equation}

\noindent the measure becomes

\begin{equation}
\label{eq:approved-20261117-5-17}
d\mu_g
=
\rho(r^2/2)\,r\,dr\,d\theta.
\end{equation}

\noindent We now introduce a new radial coordinate $R(r)$ such that this expression takes the standard polar form $R\,dR\,d\theta$. Keeping the angle fixed, we must have $R\,dR=\rho(r^2/2)r\,dr$. Integrating with the condition $R(0)=0$, we obtain

\begin{equation}
\label{eq:approved-20261117-5-18}
R^2(r)
=
2\int_0^r du\,u\,\rho(u^2/2).
\end{equation}

\noindent The new Cartesian fields are then defined by

\begin{equation}
\label{eq:approved-20261117-5-19}
\Phi^I=\frac{R(r)}{r}\varphi^I,
\qquad r>0.
\end{equation}

\noindent This is the single field redefinition we were seeking. The intermediate polar coordinates have merely allowed us to determine its radial dependence. Indeed, the Jacobian of the Cartesian transformation is

\begin{equation}
\label{eq:approved-20261117-5-20}
\det\left(
\frac{\partial\Phi^I}{\partial\varphi^J}
\right)
=
\frac{R}{r}\frac{dR}{dr}
=
\rho(r^2/2),
\end{equation}

\noindent so the original density is exactly absorbed into the coordinate transformation:

\begin{equation}
\label{eq:approved-20261117-5-21}
d\mu_g=d\Phi^1d\Phi^2.
\end{equation}

\noindent Because $\rho$ is strictly positive, $R(r)$ increases monotonically and the transformation is invertible on its image. The phase is unchanged, so the $U(1)$ symmetry continues to act as an ordinary rotation of the new Cartesian fields.

Although Eq.~\eqref{eq:approved-20261117-5-19} appears singular at $r=0$, the transformation extends smoothly through the origin when $\rho(Y)$ is smooth and positive there. Indeed,

\begin{equation}
\label{eq:approved-20261117-5-22}
\rho(r^2/2)=\rho(0)+O(r^2),
\end{equation}

\noindent which implies

\begin{equation}
\label{eq:approved-20261117-5-23}
R(r)=\sqrt{\rho(0)}\,r+O(r^3).
\end{equation}

\noindent Thus, $R(r)/r$ has a regular positive limit, and the transformation has a nonvanishing Jacobian at the origin. Its global range depends on the behavior of the density at large field values. If the integral in Eq.~\eqref{eq:approved-20261117-5-18} diverges as $r\to\infty$, the transformation covers the entire $\Phi$-plane. Otherwise, its image is a disk, which must be retained as the transformed integration domain. Flattening the density also does not imply that the metric itself becomes flat, as demonstrated by the curved unit-determinant example of Sec.~\ref{sec:4-2}.

For the particular measure introduced in Eq.~\eqref{eq:4-40},

\begin{equation}
\label{eq:approved-20261117-density}
\rho(Y)=
\sqrt{1+\frac{2\kappa Y}{M^2}},
\qquad \kappa>0,
\end{equation}

\noindent the radial integral can be performed explicitly. We find

\begin{equation}
\label{eq:approved-20261117-5-24}
R^2(r)
=
\frac{2M^2}{3\kappa}
\left[
\left(1+\frac{\kappa r^2}{M^2}\right)^{3/2}
-1
\right],
\end{equation}

\noindent whose inverse is

\begin{equation}
\label{eq:approved-20261117-5-25}
r^2(R)
=
\frac{M^2}{\kappa}
\left[
\left(1+\frac{3\kappa R^2}{2M^2}\right)^{2/3}
-1
\right].
\end{equation}

\noindent This transformation covers the complete field plane and reduces continuously to the identity as $\kappa\to0$. It therefore provides an explicit representation of our nontrivial invariant measure in terms of a flat Cartesian volume element.

The disappearance of the density from the integration measure does not, however, leave the action unchanged. To see where its field dependence has gone, consider the scalar action of Eq.~\eqref{eq:approved-20261117-5-6}. Substituting the inverse transformation $r=r(R)$, we obtain

\begin{equation}
\label{eq:approved-20261117-5-26}
S'[\Phi]
=
\int d^dx\,
\bigg[
\frac12
\left(\frac{dr}{dR}\right)^2
\partial_\mu R\,\partial^\mu R
+\frac12r^2(R)\,
\partial_\mu\theta\,\partial^\mu\theta
+U\left(\frac{r^2(R)}{2}\right)
\bigg],
\end{equation}

\noindent where

\begin{equation}
\label{eq:approved-20261117-5-27}
\frac{dr}{dR}
=
\frac{R}{r\,\rho(r^2/2)}.
\end{equation}

\noindent Here $R=\sqrt{\Phi^I\Phi^I}$ and $\theta$ is the common polar angle of the original and transformed fields. The integration variables remain the Cartesian fields $\Phi^I$, with the flat measure obtained in Eq.~\eqref{eq:approved-20261117-5-21}; the polar quantities are used only to display the transformed action.

The original kinetic term has therefore acquired field-dependent coefficients, while the potential is now evaluated at $r^2(R)/2$ rather than $R^2/2$. The source coupling and other observables must also be transformed. Consequently, although we have obtained a flat measure, the resulting theory is not described by the original canonical action written directly in terms of $\Phi^I$. Replacing the transformed action by that canonical expression would constitute a change in the quantum prescription, rather than a field redefinition of the original theory. Conversely, the derivative interactions appearing in Eq.~\eqref{eq:approved-20261117-5-26} do not imply new physical scattering effects, since they arise from an invertible change of variables. Appendix~\ref{app:flattened-one-loop} verifies this equivalence explicitly at one loop, showing how the measure dependence reappears through the fluctuation determinant of the transformed action.

There is a related way of redistributing the measure dependence that does not involve a change of field coordinates. Suppose $d\mu_0$ and $d\mu_1$ are two positive invariant measures defined on the same regulated configuration space. Their ratio,

\begin{equation}
\label{eq:approved-20261117-ratio}
f[\varphi]=\frac{d\mu_1}{d\mu_0},
\end{equation}

\noindent is an invariant scalar. We can therefore express the same functional integral using either measure, provided the action is changed accordingly:

\begin{equation}
\label{eq:approved-20261117-5-28}
\int d\mu_1\,\mathcal O\,e^{-S/\hbar}
=
\int d\mu_0\,\mathcal O\,
\exp\left[
-\frac{1}{\hbar}
\left(S-\hbar\ln f\right)
\right].
\end{equation}

\noindent Unlike the preceding field redefinition, this identity leaves the field coordinates and the field insertion $\mathcal O$ unchanged. Instead, it transfers the ratio of the two measures into the action. Because $f$ is a scalar, the shifted action has the appropriate transformation properties under field redefinitions. This is the precise sense in which a contribution associated with the functional measure can be represented as a quantum interaction.

These two constructions clarify why the freedom in the measure cannot be interpreted independently of the other ingredients of the quantum theory. A change of field variables redistributes the same information among the measure, action, and field insertions, whereas a change of reference measure can be compensated by a corresponding change in the action. Neither operation changes the complete functional integral when performed consistently. On the other hand, changing the measure while keeping an independently specified action and field insertions fixed generally changes the integration weight, as illustrated by the correlation functions of Sec.~\ref{sec:5-1}.

These distinctions become particularly transparent in the one-loop approximation, where the measure density and the Gaussian fluctuation determinant enter the same calculation. We now examine their combined contribution to the effective action.

\subsection{The one-loop effective action}
\label{sec:5-3}

The preceding discussion shows that a change of field variables can redistribute the measure dependence between the integration density and the action. We now examine how this dependence enters the one-loop effective action. To do so, we return to the generating functional in Eq.~\eqref{eq:2-10} and expand the functional integral around a classical background.

Let $\varphi_c$ be the stationary configuration of the source-dependent classical action, satisfying

\begin{equation}
\label{eq:approved-20261117-5-29}
S_{,i}[\varphi_c]=J_i,
\end{equation}

\noindent where a comma denotes a functional derivative. Introducing fluctuations through $\varphi^i=\varphi_c^i+\sqrt{\hbar}\,\eta^i$, we obtain

\begin{equation}
\label{eq:approved-20261117-5-30}
S[\varphi]-J_i\varphi^i
=
S[\varphi_c]-J_i\varphi_c^i
+\frac{\hbar}{2}\eta^iH_{ij}\eta^j
+O(\hbar^{3/2}),
\end{equation}

\noindent with $H_{ij}=S_{,ij}[\varphi_c]$. The linear term vanishes by the stationary condition, while the quadratic term determines the Gaussian fluctuation integral.

At this order, the geometric density contributes through its value at the classical background. Assuming that the Hessian is positive and nondegenerate and that the density has a regular semiclassical limit, the Gaussian integration gives

\begin{equation}
\label{eq:approved-20261117-5-31}
Z[J]
\simeq
\mathcal N
e^{-[S[\varphi_c]-J_i\varphi_c^i]/\hbar}
\frac{\sqrt{\operatorname{Det}G[\varphi_c]}}
{\sqrt{\operatorname{Det}H[\varphi_c]}}
\left[1+O(\hbar)\right],
\end{equation}

\noindent where $\mathcal N$ is independent of the background. The numerator comes from the geometric measure, whereas the denominator is the usual determinant arising from quadratic fluctuations. Both contributions belong to the same Gaussian integration and must be treated consistently.

To obtain the effective action, we introduce $W[J]=\hbar\ln Z[J]$, the mean field $\bar\varphi^i=\delta W/\delta J_i$, and the Legendre transform $\Gamma[\bar\varphi]=J_i\bar\varphi^i-W[J]$. Since $\bar\varphi=\varphi_c+O(\hbar)$, we may replace the classical background by the mean field in the one-loop contribution. The result is

\begin{equation}
\label{eq:5-12}
\Gamma[\bar\varphi]
=
S[\bar\varphi]+\Delta\Gamma_1[\bar\varphi]+O(\hbar^2),
\end{equation}

\noindent where

\begin{equation}
\label{eq:approved-20261117-5-33}
\Delta\Gamma_1[\bar\varphi]
=
\frac{\hbar}{2}
\operatorname{Tr}\ln
\left(
G^{ik}[\bar\varphi]S_{,kj}[\bar\varphi]
\right).
\end{equation}

\noindent Field-independent normalization factors and reference scales have been suppressed. The inverse metric and the Hessian therefore enter through the same operator, whose determinant provides the complete one-loop contribution. In a finite-dimensional regularization, its determinant is the ratio of the Hessian and metric determinants appearing in Eq.~\eqref{eq:approved-20261117-5-31}. This also makes clear why the contribution associated with the measure should not be added separately to Eq.~\eqref{eq:approved-20261117-5-33}.

The presence of the metric has a further geometrical significance. At a stationary point of the source-free action, the Hessian transforms as a covariant tensor under field redefinitions. The inverse metric compensates its transformation, so the mixed operator $G^{ik}S_{,kj}$ transforms by similarity and its determinant is coordinate independent. Away from such a stationary point, the ordinary effective action constructed using linear sources does not generally transform covariantly under nonlinear field redefinitions. A manifestly covariant off-shell construction requires the additional geometrical framework developed in Refs. \cite{Vilkovisky1984,DeWitt2003}.

\subsubsection{The combined operator on a constant background}
\label{sec:combined-operator}

To make the measure dependence explicit, consider the free massive scalar action used in Sec.~\ref{sec:4-2}, now expressed in terms of its two real components,

\begin{equation}
\label{eq:approved-20261117-5-34}
S_0[\varphi]
=
\frac12\int d^4x\,
\left[
\partial_\mu\varphi^I\partial^\mu\varphi^I
+m^2\varphi^I\varphi^I
\right],
\end{equation}

\noindent where $m^2>0$. We use the invariant metric introduced in Eq.~\eqref{eq:4-38},

\begin{equation}
\label{eq:approved-20261117-5-35}
g_{IJ}(\varphi)
=
\delta_{IJ}
+\frac{\kappa}{M^2}\varphi_I\varphi_J,
\qquad \kappa\geq0,
\end{equation}

\noindent and take the background $\bar\varphi^I$ to be constant.

The advantage of this example is that the classical action is quadratic, so its Hessian does not depend on the background. Any background dependence in the one-loop determinant can therefore be traced directly to the metric defining the measure.

At the chosen background, the metric has one eigenvalue parallel to $\bar\varphi^I$,

\begin{equation}
\label{eq:approved-20261117-5-36}
Q(Y)=1+\frac{2\kappa Y}{M^2},
\qquad
Y=\frac12\bar\varphi^I\bar\varphi^I,
\end{equation}

\noindent while its transverse eigenvalue is unity. The ordinary Hessian is

\begin{equation}
\label{eq:approved-20261117-5-37}
H_{Ix,Jy}
=
\delta_{IJ}
(-\partial_x^2+m^2)\delta^{(4)}(x-y).
\end{equation}

\noindent The combined operator appearing in Eq.~\eqref{eq:approved-20261117-5-33} is consequently

\begin{equation}
\label{eq:approved-20261117-5-38}
\mathscr D=G^{-1}H.
\end{equation}

\noindent Since the background is constant, Fourier transformation diagonalizes its spacetime dependence. The eigenvalues of $\mathscr D$ corresponding to longitudinal and transverse fluctuations are

\begin{equation}
\label{eq:approved-20261117-5-39}
\lambda_\parallel(p)
=
\frac{p^2+m^2}{Q(Y)},
\end{equation}

\noindent and

\begin{equation}
\label{eq:approved-20261117-5-40}
\lambda_\perp(p)=p^2+m^2.
\end{equation}

\noindent The factor $m^2/Q$ in the longitudinal eigenvalue should not be interpreted as a new physical mass, since the kinetic coefficient is rescaled by the same factor. The pole remains at $p^2=-m^2$ after analytic continuation.

We have thus reduced the one-loop expression to the determinant of an explicit differential operator. Its eigenvalues contain the dependence on the chosen measure, but evaluating their contribution requires an ultraviolet prescription. In the next subsection, we examine how this determinant is regularized and how the resulting terms enter the renormalized quantum theory.

\subsection{Regularization and renormalization}
\label{sec:5-4}

\subsubsection{Background-independent regularization}
\label{sec:fixed-modes}

The one-loop expression obtained in Sec.~\ref{sec:5-3} identifies how the geometric measure enters the effective action. Its evaluation, however, requires a prescription for regulating the functional determinant. We begin with a regulator that maintains the same integration variables as the background changes. On a lattice, this means keeping the same sites and field components, while for a constant background we can equivalently work with a fixed range of Fourier modes. This choice allows us to isolate the dependence on the metric without changing the set of fluctuations included in the calculation.

For the constant-background example of Sec.~\ref{sec:combined-operator}, the transverse eigenvalue of $\mathscr D=G^{-1}H$ is independent of $Q$, whereas the longitudinal eigenvalue differs from its value at $Q=1$ by a factor $Q^{-1}$. Each remaining longitudinal mode consequently contributes $-\ln Q$ to the difference of logarithmic determinants. The corresponding one-loop effective potentials satisfy

\begin{equation}
\label{eq:approved-20261117-5-41}
V_{1,\Lambda}(Q)-V_{1,\Lambda}(1)
=
-\frac{\hbar}{2}\ln Q\int_{p,\Lambda}1.
\end{equation}

\noindent Here the momentum integral counts the retained modes per unit spacetime volume. Since the Hessian of the free scalar action is independent of the background, the entire dependence on $Q$ originates from the metric. This is precisely the measure contribution already contained in the one-loop determinant of Eq.~\eqref{eq:approved-20261117-5-33}.

For an ultralocal metric, the same contribution can be expressed through the action--measure relation established in Sec.~\ref{sec:5-2}. Absorbing the regulated density into the exponential gives

\begin{equation}
\label{eq:approved-20261117-5-42}
S_{\mathrm{tot}}[\varphi]
=
S[\varphi]
-\hbar\operatorname{Tr}_{x,\Lambda}\ln\rho(Y).
\end{equation}

\noindent Here the trace runs over the regulated spacetime variables, since the determinant over field components has already been included in $\rho(Y)$. This rewriting is exact at the regulated level, and the explicit factor of $\hbar$ makes its leading contribution to the effective action part of the one-loop result in Eq.~\eqref{eq:approved-20261117-5-33}.

For the metric of Eq.~\eqref{eq:approved-20261117-5-35}, the density is $\rho(Y)=\sqrt{1+2\kappa Y/M^2}$. The corresponding measure contribution is

\begin{equation}
\label{eq:approved-20261117-5-43}
S_{\mathrm{meas}}[\varphi]
=
-\frac{\hbar}{2}\delta_\Lambda^{(d)}(0)
\int d^dx\,
\ln\left(1+\frac{2\kappa Y(x)}{M^2}\right),
\end{equation}

\noindent where $\delta_\Lambda^{(d)}(0)=\int_{p,\Lambda}1$ is the regulated Dirac delta evaluated at coincident points. For a constant background, this expression reproduces Eq.~\eqref{eq:approved-20261117-5-41}, while its dependence on general field configurations follows directly from the ultralocal product defining the functional measure in Sec.~\ref{sec:4-3}.

The logarithm introduces interactions even when the classical action is quadratic. To identify these interactions near the origin of field space, we expand the logarithm for $|2\kappa Y/M^2|\ll1$, obtaining

\begin{equation}
\label{eq:approved-20261117-5-44}
S_{\mathrm{meas}}[\varphi]
=
\hbar\delta_\Lambda^{(d)}(0)
\int d^dx\,
\left[
-\frac{\kappa}{M^2}Y
+\frac{\kappa^2}{M^4}Y^2
+\cdots
\right].
\end{equation}

\noindent These terms have the form of ordinary scalar interactions, with correlated coefficients because they originate from a single density function. Absorbing them into action couplings does not make them physically irrelevant. It identifies the combinations of bare action and measure parameters that must be renormalized before predictions can be compared with physical observables.

The series in Eq.~\eqref{eq:approved-20261117-5-44} converges for $|2\kappa Y/M^2|<1$, so a short truncation is useful only within that regime. The full logarithm in Eq.~\eqref{eq:approved-20261117-5-43}, however, remains defined wherever $1+2\kappa Y/M^2>0$, which includes the entire real field plane for $\kappa\geq0$. Retaining the complete expression therefore allows us to investigate its field dependence beyond the range of a truncated expansion. This extension relies on the positivity and regularity of the underlying metric, since a density that vanishes or becomes singular requires a separate treatment of its domain and the functional integral. More generally, a smooth positive density need not be analytic, and symmetry alone does not guarantee a convergent expansion over the entire field domain. Large-field analyses must therefore preserve the full density or employ an approximation justified in the relevant regime.

The local character of this contribution also allows us to organize its renormalization without expanding the logarithm. Since

\begin{equation}
\label{eq:approved-20261117-5-45}
L_\kappa(Y)\equiv
\ln\left(1+\frac{2\kappa Y}{M^2}\right),
\end{equation}

\noindent depends only on the fields at a single spacetime point, a counterterm proportional to it is local despite its nonpolynomial form. We can therefore maintain the complete function when absorbing the ultraviolet divergence. Introducing

\begin{equation}
\label{eq:approved-20261117-5-46}
C_\Lambda
=
\frac12\delta_\Lambda^{(d)}(0),
\end{equation}

\noindent the measure contribution becomes $-\hbar C_\Lambda L_\kappa(Y)$. If the bare action contains a potential term $c_B(\Lambda)L_\kappa(Y)$, its coefficient is consequently shifted to $c_B(\Lambda)-\hbar C_\Lambda$. We may absorb the regulator-dependent contribution by writing

\begin{equation}
\label{eq:approved-20261117-5-47}
c_B(\Lambda)
=
c_R(\mu)+\hbar C_\Lambda+\delta c(\Lambda,\mu),
\end{equation}

\noindent where $c_R(\mu)$ is the renormalized coefficient and $\delta c$ subtracts any further loop divergence proportional to this operator. The term $+\hbar C_\Lambda L_\kappa(Y)$ cancels the explicit measure divergence without requiring a small-field expansion. More general interactions may generate additional ultraviolet divergences, requiring other invariant operators and renormalization of the parameters entering $L_\kappa$.

The cancellation of the divergence leaves the finite coefficient $c_R$ undetermined. Its value must be fixed through an appropriate renormalization condition, experiment, or matching to an independently defined quantum theory. Keeping the full function $L_\kappa$ allows a correlated set of scalar interactions to be described by a single coefficient, although additional invariant operators remain admissible in a general effective theory. The physical significance of these correlations consequently depends on how the action and measure are matched. Applications in which such logarithmic contributions modify scalar potentials are discussed in Refs. \cite{Kuntz2024,Berganholi2025}.

To see explicitly how the divergence absorbed into $c_B(\Lambda)$ depends on the ultraviolet prescription, consider a smooth Euclidean-invariant momentum cutoff. For example,

\begin{equation}
\label{eq:approved-20261117-5-48}
\delta_\Lambda^{(d)}(0)
=
\int\frac{d^dp}{(2\pi)^d}
e^{-p^2/\Lambda^2}
=
\frac{\Lambda^d}{(4\pi)^{d/2}}.
\end{equation}

\noindent The resulting power divergence appears in $C_\Lambda$ and is compensated by the corresponding term in the bare action. On curved backgrounds, an analogous trace may be regulated covariantly using heat-kernel methods, with the appropriate curvature-dependent counterterms.

Dimensional regularization treats the same ultralocal contribution differently. For the configuration-space metric in Eq.~\eqref{eq:4-45}, the formal metric trace factorizes as

\begin{equation}
\label{eq:approved-20261117-5-49}
\operatorname{Tr}\ln G
=
\delta^{(d)}(0)
\int d^dx\,\ln\det g(\varphi(x)),
\end{equation}

\noindent up to field-independent terms. The coincident-point factor is a scaleless momentum integral, for which dimensional regularization gives

\begin{equation}
\label{eq:approved-20261117-5-50}
\delta^{(d)}(0)
=
\int\frac{d^dp}{(2\pi)^d}\,1
=0.
\end{equation}

\noindent The explicit measure contact term consequently vanishes in this prescription. The renormalized coefficient of $L_\kappa$, however, remains an independent quantity fixed by the matching conditions. In particular, a theory defined with a cutoff may keep a finite logarithmic interaction after being expressed in dimensional regularization. Agreement between the two descriptions requires the corresponding translation of the renormalized couplings.

This conclusion holds for the factorized ultralocal trace considered here. Its scaleless character is unaffected by the magnitude of $Y$, provided the factorization remains valid. For more general metrics containing derivatives or nonlocal kernels, the functional determinant can have additional momentum and background dependence, and its regularization must be examined directly. The same care is required when comparing different prescriptions for regulating the combined operator $\mathscr D$, to which we now turn.

\subsubsection{Proper-time regularization of the combined operator}
\label{sec:proper-time}

The preceding calculation kept the integration modes fixed while changing the metric. We now consider a prescription in which the ultraviolet cutoff acts directly on the eigenvalues of the combined operator $\mathscr D=G^{-1}H$. Proper-time regularization provides a convenient way to implement this choice, and related prescriptions involving the field-space metric have been discussed in Ref. \cite{Bonanno2025}.

Introducing the proper-time parameter $\sigma$, we define the regulated one-loop contribution by

\begin{equation}
\label{eq:approved-20261117-5-51}
\Delta\Gamma_{1,\Lambda}^{\mathrm{PT}}
=
-\frac{\hbar}{2}
\int_{\Lambda^{-2}}^\infty
\frac{d\sigma}{\sigma}\,
\operatorname{Tr}e^{-\sigma\mathscr D}.
\end{equation}

\noindent We again consider a constant background and subtract the result at $Q=1$, removing field-independent normalization terms.

The longitudinal eigenvalue of $\mathscr D$, derived in Eq.~\eqref{eq:approved-20261117-5-39}, gives the suppression factor

\begin{equation}
\label{eq:approved-20261117-5-52}
\exp\left[
-\frac{p^2+m^2}{Q\Lambda^2}
\right]
\end{equation}

\noindent at the lower proper-time limit. Its characteristic momentum scale is therefore $\sqrt Q\,\Lambda$, which varies with the background. This prescription consequently suppresses fluctuations according to the spectrum of $\mathscr D$, whereas the regulator in Sec.~\ref{sec:fixed-modes} retains a fixed set of Fourier modes. The distinction follows from the particular operator used to define the cutoff.

The resulting determinant can be evaluated explicitly. Integrating the longitudinal eigenvalue over momentum, we obtain

\begin{equation}
\label{eq:approved-20261117-5-53}
\frac{1}{V_4}
\operatorname{Tr}_{\parallel}e^{-\sigma\mathscr D}
=
\int\frac{d^4p}{(2\pi)^4}
e^{-\sigma(p^2+m^2)/Q}
=
\frac{Q^2}{(4\pi\sigma)^2}
e^{-\sigma m^2/Q},
\end{equation}

\noindent where $V_4$ denotes the Euclidean spacetime volume. The transverse contribution is independent of $Q$ and therefore cancels in the subtraction. The longitudinal part of the one-loop effective potential becomes

\begin{equation}
\label{eq:approved-20261117-5-54}
V_{1,\parallel}^{\mathrm{PT}}(Q)
=
-\frac{\hbar Q^2}{32\pi^2}
\int_{\Lambda^{-2}}^\infty
d\sigma\,\sigma^{-3}e^{-\sigma m^2/Q}.
\end{equation}

\noindent To isolate the dependence on $Q$, we introduce $\tau=\sigma/Q$. The factor $Q^2$ multiplying the integral cancels against the rescaling of the proper-time measure, while the lower integration limit becomes $1/(Q\Lambda^2)$. Subtracting the result at $Q=1$, we find

\begin{equation}
\label{eq:approved-20261117-5-55}
\Delta V_{1,\Lambda}^{\mathrm{PT}}(Q)
=
-\frac{\hbar}{32\pi^2}
\int_{1/(Q\Lambda^2)}^{1/\Lambda^2}
d\tau\,\tau^{-3}e^{-m^2\tau}.
\end{equation}

\noindent This expression makes the regulator dependence particularly transparent. All dependence on $Q$ has been transferred to the lower limit of the proper-time integral. For fixed positive $Q$ and sufficiently large $\Lambda$, we can expand the exponential over the short integration interval. Integrating the resulting terms gives

\begin{equation}
\label{eq:approved-20261117-5-56}
\Delta V_{1,\Lambda}^{\mathrm{PT}}(Q)
=
-\frac{\hbar\Lambda^4}{64\pi^2}(Q^2-1)
+\frac{\hbar m^2\Lambda^2}{32\pi^2}(Q-1)
-\frac{\hbar m^4}{64\pi^2}\ln Q
+O\left(\frac{\hbar m^6}{\Lambda^2}\right).
\end{equation}

\noindent Since $Q=1+2\kappa Y/M^2$, the quartic divergence generates contributions proportional to both $Y$ and $Y^2$, while the quadratic divergence contributes only a term proportional to $Y$. They can be absorbed into the corresponding scalar-potential counterterms. After subtracting these divergences, the remaining field-dependent contribution is

\begin{equation}
\label{eq:approved-20261117-5-57}
\Delta V_{1,\mathrm{sub}}^{\mathrm{PT}}(Y)
=
-\frac{\hbar m^4}{64\pi^2}
\ln\left(1+\frac{2\kappa Y}{M^2}\right).
\end{equation}

\noindent No small-field expansion of the logarithm was required to obtain this result. It describes the one-loop effective potential on a constant background, maintaining the complete dependence on the metric eigenvalue $Q$. Computing derivative terms for nonconstant backgrounds would require evaluating the heat kernel of $\mathscr D[\bar\varphi]$, including its position-dependent coefficients.

The result differs from the background-independent calculation because the two prescriptions regulate the ultraviolet fluctuations differently. In Sec.~\ref{sec:fixed-modes}, the metric dependence appeared through a contact term counting the retained integration modes. In the present calculation, the metric changes the momentum suppression scale, producing the field-dependent terms in Eq.~\eqref{eq:approved-20261117-5-56}. The shifted proper-time limit in Eq.~\eqref{eq:approved-20261117-5-55} displays the origin of this difference explicitly. A related rescaling of proper-time cutoffs under field transformations appears in Ref. \cite{FallsHerreroValea2019}.

Both calculations originate from the same formal one-loop determinant. Their regulated results differ because the cutoff prescriptions differ, and the corresponding renormalized theories must be compared using common physical conditions. In particular, the finite logarithm in Eq.~\eqref{eq:approved-20261117-5-57} is a contribution obtained with the proper-time prescription after subtracting its power divergences. Its coefficient is still subject to finite renormalization.

We can illustrate this matching directly. Suppose we use as a reference the dimensionally regularized description of Sec.~\ref{sec:fixed-modes}, with a renormalization condition that sets the finite coefficient of $L_\kappa(Y)$ to zero at the order considered. Since the explicit measure contact term vanishes in that prescription, the same condition can be imposed in the proper-time calculation by introducing the finite counterterm

\begin{equation}
\label{eq:approved-20261117-5-58}
\delta S_{\mathrm{fin}}^{\mathrm{PT}}
=
\frac{\hbar m^4}{64\pi^2}
\int d^4x\,L_\kappa(Y).
\end{equation}

\noindent This term cancels the finite contribution in Eq.~\eqref{eq:approved-20261117-5-57}, so the two prescriptions give the same renormalized effective potential at the displayed order. The counterterm belongs to the regulator-dependent bare action used to define the renormalized theory. It is introduced at order $\hbar$ and therefore leaves unchanged the free classical Hessian used in our one-loop calculation.

The matching condition, however, need not require a vanishing logarithmic interaction. An independent canonical prescription or a physical renormalization condition may instead fix a nonzero coefficient for $L_\kappa(Y)$. In that case, the finite counterterms must be chosen so that both regularizations reproduce the same coefficient and consequently the same renormalized observables. The logarithm obtained in Eq.~\eqref{eq:approved-20261117-5-57} is therefore an intermediate contribution of the proper-time calculation, whose physical significance is determined only after the quantum prescription has been specified.

The analysis shows how the geometric measure enters the one-loop effective action and how different ultraviolet prescriptions distribute its contributions between explicit loop corrections and renormalized couplings. Symmetry restricts the admissible densities, while renormalization and matching determine how a particular choice enters the quantum theory. In the next subsection, we examine further physical requirements on the complete action--measure prescription, beginning with reflection positivity.

\subsection{Physical consistency and canonical matching}
\label{sec:5-5}

\subsubsection{Reflection positivity}
\label{sec:reflection-positivity}

In a Hilbert-space formulation, physical states must have nonnegative squared norms. The Euclidean counterpart of this requirement is reflection positivity, which relates field insertions at positive Euclidean times to their reflected counterparts at negative times \cite{OsterwalderSchrader1973}. To understand this relation, we can begin with ordinary quantum mechanics and examine how the positivity of the Hilbert-space inner product appears in Euclidean correlation functions.

Consider a self-adjoint Hamiltonian $H$, with vacuum $|0\rangle$ satisfying $H|0\rangle=0$, and a Hermitian operator $\hat O$. After Wick rotation, the Euclidean two-point function between insertions at times $-t$ and $t$, with $t>0$, takes the form

\begin{equation}
\label{eq:approved-20261117-5-59}
\langle O_E(-t)O_E(t)\rangle_E
=
\langle0|\hat Oe^{-2tH}\hat O|0\rangle
=
\left\|e^{-tH}\hat O|0\rangle\right\|^2
\geq0.
\end{equation}

\noindent Here we have set $\hbar=1$ for simplicity. The first equality follows from the Euclidean continuation of the time-ordered two-point function, while the second uses the self-adjointness of $H$ to identify the two halves of the Euclidean evolution as adjoints of one another. The nonnegativity of the correlation function is therefore a consequence of the positive Hilbert-space norm.

The same reasoning applies to states constructed from several field insertions and their linear combinations. In the Euclidean description, the adjoint operation reverses the order of the insertions, reflects their time arguments, and conjugates their coefficients. Reflection positivity expresses the resulting requirement directly in terms of Euclidean correlation functions, without assuming that a Hilbert space has already been constructed.

To formulate this condition in the functional integral, let $F[\varphi]$ be a complex-valued functional depending only on fields at positive Euclidean times. It may represent a smeared field insertion or a linear combination of products of fields. Choosing the reflection plane at $\tau=0$, we define the reflected field configuration by applying the time-reflection operator $\theta$

\begin{equation}
\label{eq:approved-20261117-5-60}
(\theta\varphi)(\tau,\mathbf x)
=
\varphi(-\tau,\mathbf x).
\end{equation}

\noindent The reflection of $F$ includes complex conjugation,

\begin{equation}
\label{eq:approved-20261117-5-61}
(\Theta F)[\varphi]
=
\overline{F[\theta\varphi]},
\end{equation}

\noindent so that $\Theta F$ depends on fields at negative Euclidean times. Reflection positivity then requires

\begin{equation}
\label{eq:approved-20261117-5-62}
\langle(\Theta F)F\rangle\geq0
\end{equation}

\noindent for every admissible functional $F$ supported at positive times. This expectation value is the Euclidean expression from which a squared state norm can be reconstructed. The condition is central to the Osterwalder--Schrader reconstruction of a Hilbert-space quantum theory \cite{OsterwalderSchrader1973}.

It is important to distinguish this requirement from the positivity properties already imposed on our geometric construction. A positive-definite configuration-space metric assigns positive squared lengths to field variations, and its determinant defines a positive integration density. Consequently, ordinary expectations of $|F[\varphi]|^2$ are nonnegative whenever the complete Euclidean integration weight is positive. Reflection positivity involves a different pairing because $F$ and $\Theta F$ depend on fields on opposite sides of the time plane. Its sign therefore depends on the correlations established by the complete action--measure weight.

For the ultralocal densities considered in Sec.~\ref{sec:4}, this additional requirement can be analyzed rather simply. Suppose we start from a reflection-positive Euclidean theory, with normalized expectations denoted by $\langle\cdot\rangle_0$, and multiply its measure by a strictly positive density of the form

\begin{equation}
\label{eq:approved-20261117-5-63}
\rho_G[\varphi]
=
\prod_x\rho(Y(x)).
\end{equation}

\noindent We use a reflection-compatible regularization in which the integration variables can be divided into positive- and negative-time halves, without fixed points on the reflection plane. The original action may couple fields across this plane, provided the reference theory satisfies Eq.~\eqref{eq:approved-20261117-5-62}.

The ultralocal character of the density allows us to separate the contributions from the two halves. Defining

\begin{equation}
\label{eq:approved-20261117-5-64}
\rho_+[\varphi]
=
\prod_{\tau>0,\mathbf x}\rho(Y(\tau,\mathbf x)),
\end{equation}

\noindent the corresponding negative-time factor is obtained by replacing each positive time $\tau$ with its reflected value $-\tau$. Indeed, applying the reflection defined in Eq.~\eqref{eq:approved-20261117-5-61} to $\rho_+$ gives

\begin{equation}
\label{eq:approved-20261117-5-65}
(\Theta\rho_+)[\varphi]
=
\prod_{\tau>0,\mathbf x}
\rho(Y(-\tau,\mathbf x))
=
\prod_{\tau<0,\mathbf x}
\rho(Y(\tau,\mathbf x)).
\end{equation}

\noindent The complex conjugation has no effect because the density is real and positive. Since the same function $\rho(Y)$ is used at every point, Eq.~\eqref{eq:approved-20261117-5-65} is precisely the product of the density factors over the negative-time half. The complete functional density therefore factorizes as

\begin{equation}
\label{eq:approved-20261117-5-66}
\rho_G[\varphi]
=
(\Theta\rho_+)\rho_+.
\end{equation}

\noindent This factorization allows us to relate the reflected expectation in the geometric theory to the corresponding expectation in the reference theory.

Indeed, using the normalized relation between geometric and flat-measure expectations established in Sec.~\ref{sec:5-1}, we find

\begin{equation}
\label{eq:approved-20261117-5-67}
\langle(\Theta F)F\rangle_G
=
\frac{
\langle(\Theta F)F(\Theta\rho_+)\rho_+\rangle_0
}{
\langle(\Theta\rho_+)\rho_+\rangle_0
}.
\end{equation}

\noindent Since $\Theta$ acts multiplicatively on products of bosonic field functionals, the numerator can be rearranged to give

\begin{equation}
\label{eq:approved-20261117-5-68}
\langle(\Theta F)F\rangle_G
=
\frac{
\langle\Theta(\rho_+F)(\rho_+F)\rangle_0
}{
\langle(\Theta\rho_+)\rho_+\rangle_0
}
\geq0.
\end{equation}

\noindent The numerator is an expectation in the reference theory, with $F$ replaced by the positive-time functional $\rho_+F$. It is therefore nonnegative by the assumed reflection positivity of that theory. The denominator supplies the normalization and is strictly positive for a convergent integral with a strictly positive density. Thus, provided the required expectations exist, multiplying a reflection-positive theory by a positive ultralocal density preserves reflection positivity.

In particular, the scalar family constructed in Sec.~\ref{sec:4-2} has density

\begin{equation}
\label{eq:approved-20261117-5-69}
\rho(Y)
=
\sqrt{1+\frac{2\kappa Y}{M^2}},
\qquad \kappa\geq0.
\end{equation}

\noindent It satisfies the conditions of the preceding argument for every allowed $\kappa$, when used with a convergent, reflection-positive reference theory. Reflection positivity therefore places no further restriction on this parameter within the family considered. The example illustrates how a physically necessary consistency condition can still leave the measure undetermined.

The preservation argument above relies on the factorization of the ultralocal density across the reflection plane. A metric coupling field variations at different Euclidean times may produce a density without this property. To examine the consequences, consider a finite-dimensional model in which the fields are maintained at two reflected spacetime points $x_+$ and $x_-$, with $x_+\neq x_-$. At each point, we have two real field components $\varphi^I(x_\pm)$, $I=1,2$, and define $Y_\pm=\varphi^I(x_\pm)\varphi^I(x_\pm)/2$.

Using the condensed-index notation of Sec.~\ref{sec:2-2}, we choose the diagonal components of the configuration-space metric to be

\begin{equation}
\label{eq:approved-20261117-5-70}
G_{Ix_\pm,Jx_\pm}
=u(Y_\pm)\delta_{IJ},
\end{equation}

\noindent and its off-diagonal components to be

\begin{equation}
\label{eq:approved-20261117-5-71}
G_{Ix_+,Jx_-}
=
G_{Ix_-,Jx_+}
=
-t\delta_{IJ}.
\end{equation}

\noindent Here $t$ is a positive constant and $u(Y)$ is a smooth, nonconstant function satisfying $u(Y)>t>0$. These conditions ensure that the resulting four-dimensional configuration-space metric is positive definite. The metric is also invariant under simultaneous global $O(2)$ rotations of the fields at both points. Its off-diagonal components couple field variations at distinct spacetime points, making it non-ultralocal.

The determinant gives the corresponding density,

\begin{equation}
\label{eq:approved-20261117-5-72}
\rho(\varphi_+,\varphi_-)
=
\sqrt{\det G}
=u(Y_+)u(Y_-)-t^2,
\end{equation}

\noindent which is strictly positive for every configuration. We therefore have a positive, symmetry-preserving metric and a positive density, just as in the ultralocal construction. The difference lies in the dependence of the density on the fields at both reflected points.

To determine whether this density preserves reflection positivity, we first choose a simple reference theory that already satisfies the condition. We take its Euclidean action to be a sum of independent contributions from the two points, so that its integration weight factorizes as $w(\varphi_+)w(\varphi_-)$, where $w(\varphi)=e^{-v(Y)/\hbar}>0$ and the potential $v(Y)$ is sufficiently confining to make the required integrals finite.

The factorized weight makes reflection positivity of the reference theory straightforward to verify. For a theory with partition function $Z>0$, define the unnormalized reflection-positivity quadratic form by

\begin{equation}
\label{eq:approved-20261117-5-73}
\mathcal Q[F]\equiv Z\langle(\Theta F)F\rangle.
\end{equation}

\noindent Since $Z$ is positive, reflection positivity is equivalent to requiring $\mathcal Q[F]\geq0$ for every admissible $F$. We use a subscript $0$ for the reference theory. A positive-time functional $F$ depends only on $\varphi_+$, while its reflected counterpart depends on $\varphi_-$. Their unnormalized reflected expectation therefore becomes

\begin{equation}
\label{eq:approved-20261117-5-74}
\mathcal Q_0[F]
=
\int d^2\varphi_+\,d^2\varphi_-\,
 w(\varphi_+)w(\varphi_-)
\overline{F(\varphi_-)}F(\varphi_+)
=
\left|
\int d^2\varphi\,w(\varphi)F(\varphi)
\right|^2
\geq0.
\end{equation}

\noindent The two integrations separate because the reference weight contains no coupling between the points. The result is an absolute square, which is nonnegative for every admissible $F$. Dividing by the positive partition function preserves this inequality, so the reference theory is reflection positive.

We now include the density obtained from the non-ultralocal metric. To simplify the notation, define the two-component field values

\begin{equation}
\label{eq:approved-20261117-5-75}
\xi^I\equiv\varphi^I(x_+),
\qquad
\zeta^I\equiv\varphi^I(x_-).
\end{equation}

\noindent Thus $\xi$ and $\zeta$ represent the field values at positive and negative Euclidean times, respectively. Since $F$ depends only on the positive-time field, its reflection is $(\Theta F)(\xi,\zeta)=\overline{F(\zeta)}$.

With the additional density included, the quadratic form defined in Eq.~\eqref{eq:approved-20261117-5-73} becomes

\begin{equation}
\label{eq:approved-20261117-5-76}
\mathcal Q[F]
=
\int d^2\xi\,d^2\zeta\,
\overline{F(\zeta)}w(\zeta)
\rho(\xi,\zeta)w(\xi)F(\xi).
\end{equation}

\noindent Reflection positivity therefore requires $\mathcal Q[F]\geq0$ for every admissible positive-time functional $F$.

The density in Eq.~\eqref{eq:approved-20261117-5-72} has the form $\rho(\xi,\zeta)=u_\xi u_\zeta-t^2$, where $u_\xi=u(Y(\xi))$ and $u_\zeta=u(Y(\zeta))$. Substituting this expression into Eq.~\eqref{eq:approved-20261117-5-76}, both terms separate into products of independent integrals. We obtain

\begin{equation}
\label{eq:approved-20261117-5-77}
\mathcal Q[F]
=
\left|
\int d^2\xi\,w(\xi)u_\xi F(\xi)
\right|^2
-
t^2
\left|
\int d^2\xi\,w(\xi)F(\xi)
\right|^2.
\end{equation}

\noindent Although the density is positive at every configuration, the reflected expectation is now a difference of two squares. We can make it negative by choosing a test function for which the first integral vanishes while the second remains nonzero.

To construct such a function, define

\begin{equation}
\label{eq:approved-20261117-5-78}
I_n
=
\int d^2\xi\,w(\xi)u_\xi^n,
\qquad n=0,1,2.
\end{equation}

\noindent We then choose

\begin{equation}
\label{eq:approved-20261117-5-79}
F(\xi)
=
1-\frac{I_1}{I_2}u_\xi.
\end{equation}

\noindent The first integral in Eq.~\eqref{eq:approved-20261117-5-77} becomes $I_1-(I_1/I_2)I_2=0$, whereas the second becomes $I_0-I_1^2/I_2$. Consequently,

\begin{equation}
\label{eq:approved-20261117-5-80}
\mathcal Q[F]
=
-t^2
\left(
I_0-\frac{I_1^2}{I_2}
\right)^2.
\end{equation}

\noindent To establish that this expression is strictly negative, we must show that the term inside the parentheses cannot vanish. From the definitions in Eq.~\eqref{eq:approved-20261117-5-78}, we find

\begin{equation}
\label{eq:approved-20261117-5-81}
\begin{aligned}
I_0I_2-I_1^2
=
\frac12
\int d^2\xi\,d^2\zeta\,
w(\xi)w(\zeta)
(u_\xi-u_\zeta)^2.
\end{aligned}
\end{equation}

\noindent The integrand is nonnegative, and because $u$ is nonconstant while $w$ is strictly positive, the integral is strictly positive. It follows that $I_0I_2>I_1^2$. Since $I_2>0$, we obtain

\begin{equation}
\label{eq:approved-20261117-5-82}
I_0-\frac{I_1^2}{I_2}>0.
\end{equation}

\noindent Substituting this inequality into Eq.~\eqref{eq:approved-20261117-5-80} finally gives

\begin{equation}
\label{eq:approved-20261117-5-83}
\mathcal Q[F]<0.
\end{equation}

\noindent We have therefore constructed an explicit positive-time functional whose reflected expectation is negative. The example violates reflection positivity despite the positive definiteness of the configuration-space metric and the strict positivity of its invariant density.

This example demonstrates that positivity of the configuration-space metric and invariance of its volume density do not guarantee reflection positivity. The failure arises from the correlations between opposite time slices introduced by the non-ultralocal density. The ultralocal construction considered earlier preserves reflection positivity when its positive density multiplies an already reflection-positive theory, because the density factorizes as in Eq.~\eqref{eq:approved-20261117-5-66}. More generally, reflection positivity must be tested using the complete action--measure weight. The action--measure rewriting of Sec.~\ref{sec:5-2} leaves that weight unchanged and therefore preserves the outcome of the test.

Reflection positivity can consequently exclude some invariant measures while leaving others undetermined. Further constraints on the remaining freedom can be obtained from an independent quantization prescription, as we discuss in the next subsection.

\subsubsection{Canonical matching}
\label{sec:canonical-matching}

Reflection positivity provides a consistency condition that can exclude some invariant measures, while leaving others undetermined. Further information can be obtained from an independent quantization prescription. When canonical momentum integration is available, for example, it provides a configuration-space weight that can be compared with the measure constructed from the Killing equations.

To make this comparison, we must use the same field variables, integration domain, and a compatible regularization in both descriptions. Equality of the regulated weights then requires

\begin{equation}
\label{eq:approved-20261117-5-84}
\rho_{\mathrm{sym}}[\varphi]\,
e^{-S_{\mathrm{sym}}[\varphi]/\hbar}
=
\mathcal N\,
\rho_{\mathrm{can}}[\varphi]\,
e^{-S_{\mathrm{can}}[\varphi]/\hbar},
\end{equation}

\noindent where $\mathcal N$ is a field-independent normalization. The sources and observables must also be treated consistently so that the two sides define the same correlation functions.

For the Gaussian momentum integration discussed in Sec.~\ref{sec:2-1}, the canonical density $\rho_{\mathrm{can}}$ contains the determinant of the kinetic matrix, while $S_{\mathrm{can}}$ includes any ordering and time-slicing contributions required by the quantization prescription. The symmetry-based construction supplies candidate densities $\rho_{\mathrm{sym}}$, whose remaining freedom can then be constrained by comparing the full weights. If the action and its quantum corrections are independently specified, this comparison may determine the measure uniquely.

For more general Hamiltonians, the momentum integration may produce a dependence on the fields and their derivatives that cannot be separated into an ultralocal density and a conventional action. The comparison must then be carried out at the level of the complete regulated weight. This is also consistent with the action--measure relation derived in Sec.~\ref{sec:5-2}, since the same quantum theory can admit different representations in which contributions are redistributed between the density and the action.

In an effective field theory, the matching procedure is naturally performed order by order. The action and measure can both contain terms organized in an expansion, and their coefficients contribute together to physical quantities. Matching therefore requires agreement of specified renormalized correlation functions or amplitudes to the working order, rather than exact equality of the microscopic integration weights. The freedom in the measure is consequently constrained together with the couplings of the effective action.

The construction developed in this paper thus provides a systematic way to identify measures compatible with the prescribed symmetries. Reflection positivity restricts which of these measures can enter a consistent Euclidean quantum theory, while canonical matching and independent quantum information can determine the remaining freedom. These requirements act on the complete quantum prescription, providing the additional information needed to select a theory from the family of invariant measures.

\section{Discussion and conclusions}
\label{sec:6}

The functional measure is an essential ingredient in the definition of a quantum field theory, although its construction is often less straightforward than that of the action. Canonical quantization provides a familiar prescription when the integration over momenta is Gaussian, but more general interactions may lead to a considerably more complicated configuration-space weight. In such cases, the symmetries of the classical theory provide an alternative source of information that can be used to constrain the measure independently of its canonical derivation.

In this paper, we have developed a geometric construction in which the known symmetry transformations determine vector fields on configuration space. By requiring these vector fields to satisfy the Killing equations, we obtain metrics whose volume elements define invariant functional measures. The construction makes direct use of classical symmetries without requiring the configuration-space metric to coincide with the coefficient of the kinetic term. An important consequence is that the freedom in the metric can exceed that of the measure itself, since geometrically distinct metrics may have identical volume densities. We have further established that, for compact symmetry groups, every smooth positive invariant density admits an invariant metric realization at finite regularization, provided no additional restrictions are imposed on the metric. The scalar examples illustrate how the freedom left by this construction depends on the symmetry group, ranging from an essentially unique measure for the sphere to families of invariant densities for the complex scalar.

The existence of these families raises questions concerning their physical interpretation. Although the Ward identities impose the same symmetry constraints on every admissible density, they do not generally determine the corresponding correlation functions. We have shown that understanding this freedom requires considering the measure together with the action and observables. In particular, field redefinitions can redistribute the measure dependence without changing the quantum theory, while changes of reference measure can be represented by corresponding contributions to the action. The one-loop effective action makes this relationship explicit and shows how regularization and renormalization enter the comparison between different prescriptions. Thus, while measure-dependent interactions can affect observables, their finite renormalized coefficients are not predicted by symmetry alone and must be fixed through appropriate renormalization conditions.

Symmetry therefore provides a systematic construction of candidate measures, whose remaining freedom must be constrained by additional physical requirements. We have examined these requirements through reflection positivity, showing that positive ultralocal densities preserve this property when the reference theory is reflection positive. For non-ultralocal measures, however, positivity and symmetry invariance of the configuration-space metric do not guarantee reflection positivity. Further constraints can then be obtained by matching the action and measure to an independent canonical quantization prescription when available.

Our analysis has focused on nonanomalous bosonic symmetries. Extending the construction to fermionic and gauge theories would broaden its applicability and provide further opportunities to investigate the relation between symmetry and the functional measure. The geometric approach developed here already provides a systematic framework for constructing invariant measures when their direct canonical derivation is difficult, while distinguishing the freedom permitted by symmetry from the additional physical information required to define the quantum theory.

\section*{Acknowledgments}

The authors are grateful to the National Council for Scientific and Technological Development
(CNPq) and the Brazilian Federal Agency for Support and Evaluation of Graduate Education (CAPES)
for financial support. IK is funded by CNPq grants nos.~304635/2026-0 and 401567/2023-0.
\appendix
\section{One-loop expansion after flattening the measure}
\label{app:flattened-one-loop}

The flattening map provides a direct check of the one-loop result if the sources are transformed
with the action. Work at a common finite lattice regulator and write the product density as
\begin{equation}
\label{eq:app-product-density}
\mathcal P_\Lambda[\varphi]=\prod_n\rho(Y_n),
\end{equation}
where
\begin{equation}
\label{eq:app-site-modulus}
Y_n=\frac12\varphi_n^I\varphi_n^I.
\end{equation}
This is the regulated version of $\rho_G[\varphi]$, up to field-independent factors.
Let $\varphi^i=\mathcal F^i(\Phi)$ denote the inverse map, with Jacobian
\begin{equation}
\label{eq:app-Jacobian}
\mathcal J^i{}_{j'}=\frac{\partial\mathcal F^i}{\partial\Phi^{j'}}.
\end{equation}
Flattening the measure gives
\begin{equation}
\label{eq:app-Jacobian-determinant}
\det\mathcal J=\mathcal P_\Lambda[\mathcal F(\Phi)]^{-1}.
\end{equation}
The unprimed and primed indices combine the field component and lattice site in the original
and transformed variables, respectively. The determinant is positive for the radial map.
For the free action, write
\begin{equation}
\label{eq:app-free-action}
S_0[\varphi]=\frac12\varphi^i\mathcal A_{ij}\varphi^j,
\end{equation}
where the positive lattice quadratic form $\mathcal A$ includes the chosen lattice normalization
factors. The flat-measure generating functional is then
\begin{equation}
\label{eq:app-flat-Z}
Z_\rho[J]=\int d\Phi\,
\exp\left[-\frac1\hbar\left(
S_0[\mathcal F(\Phi)]-J_i\mathcal F^i(\Phi)\right)\right],
\end{equation}
with $d\Phi$ the Cartesian product measure over the retained variables. The source couples to
the original observable expressed in the new fields. Replacing it by a linear source for
$\Phi$ would define a different interpolating-field effective action.

To perform the Gaussian expansion, denote the expression in parentheses by
$\mathcal Q[\Phi;J]=S_0[\mathcal F(\Phi)]-J_i\mathcal F^i(\Phi)$. Its ordinary Hessian is
\begin{equation}
\label{eq:app-source-Hessian}
\mathcal Q_{,i'j'}=
\mathcal J^i{}_{i'}\mathcal A_{ij}\mathcal J^j{}_{j'}
+\left(\mathcal A_{ij}\mathcal F^j-J_i\right)\mathcal F^i{}_{,i'j'}.
\end{equation}
Invertibility of $\mathcal J$ implies $\mathcal A\mathcal F=J$ at the source-dependent saddle.
The second term therefore vanishes there, including at nonzero source, and
\begin{equation}
\label{eq:app-saddle-Hessian}
\mathcal Q''=\mathcal J^T\mathcal A\mathcal J.
\end{equation}
Consequently,
\begin{equation}
\label{eq:app-saddle-determinant}
\det\mathcal Q''=(\det\mathcal J)^2\det\mathcal A
=\frac{\det\mathcal A}{\mathcal P_\Lambda^2}.
\end{equation}
Gaussian integration supplies $(\det\mathcal Q'')^{-1/2}$, so the original density reappears
in the numerator. Taking the Legendre transform with respect to the original sources, whose
mean field is $\bar\varphi^i=\delta(\hbar\ln Z_\rho)/\delta J_i$, gives
\begin{equation}
\label{eq:app-effective-action}
\Gamma_\rho[\bar\varphi]
=S_0[\bar\varphi]
+\frac\hbar2\operatorname{Tr}\ln\mathcal A
-\hbar\ln\mathcal P_\Lambda[\bar\varphi]
+O(\hbar^2),
\end{equation}
up to field-independent constants. Here $\operatorname{Tr}$ is the regulated functional trace, represented by the finite matrix trace over
all remaining component and site indices. This agrees with Eq.~\eqref{eq:5-12}. The density
has reappeared through the Hessian determinant of the transformed action and transformed
source term, although the Cartesian integration measure is flat.

For the illustrative density, the recovered contribution is
\begin{equation}
\label{eq:app-log-density}
-\hbar\ln\mathcal P_\Lambda[\bar\varphi]
=-\frac\hbar2\sum_n
\ln\left(1+\frac{2\kappa\bar Y_n}{M^2}\right),
\end{equation}
where
\begin{equation}
\label{eq:app-mean-modulus}
\bar Y_n=\frac12\bar\varphi_n^I\bar\varphi_n^I.
\end{equation}
It preserves the exact field dependence at the displayed loop order and reproduces the contact
trace in continuum notation. The check uses the same finite regulator in both variables.
An independently imposed spectral cutoff must instead be related to it by the matching
discussed in Sec.~\ref{sec:proper-time}; flattening alone does not remove that distinction.

\clearpage
{\small
\setlength{\bibsep}{2pt}
\bibliographystyle{unsrtnat}
\bibliography{references}
}
\end{document}